# Effect of sintering temperature, post annealing and aging treatment on local functional and nano scratch behavior of spark plasma sintered NiTi alloy

A. Bhardwaj[1], Ubaid Ahmed[1,2], O. Tyc[1], J. Kopeček[1], S. Habr[1], E. Iaparova[1], S. Samal[1]

[1] FZU, Institute of Physics of the Czech Academy of Sciences, Na Slovance 2, Prague 8, 182 21, Czech Republic.

[2]Department of Condensed Matter Physics, Charles University, Prague, Czech Republic

## Abstract

NiTi shape memory alloys were processed using spark plasma sintering (SPS) technology. The influence of processing route involving high temperature sintering followed by single step annealing and aging treatments was systematically investigated. Relationship of microstructure evolution, porosity, densification behavior, phase transformation characteristics, scratch behavior and functional performance with process parameters were evaluated. The annealing leads to sharper as well as more defined phase transformations, lower hardness and better compaction when compared to SPS samples. On other hand, aging (at 350 °C) of annealed SPS samples precipitates the $Ni_4Ti_3$ which enhances the localized scratch behavior and functional properties when compared to SPS and post annealed SPS NiTi samples evaluated from nanoindentation. The combined effect of sintering temperature (at 1100 °C) and annealing treatment have resulted in the best compaction (0.24% porosity) while SPS sample sintered at 1150 °C (SA1150) demonstrates 0.86% porosity. Best combination of functional properties (stable recovered depth of 0.2 μm, recovery ratio ~ 99.5%, accumulated unrecovered depth (AUD) ~0.03 μm for 200 cycles and average coefficient of friction CoF ~0.18) were observed after aging the post annelid SPS samples sintered at 1150 °C (SAA1150) when compared among the other SPS samples. The SAA1150 shows ~16.9 % higher recovered depth, ~40.5% lower AUD, ~14.5% lower CoF when compared to the other SPS samples. The presented process - structure - property relationship for NiTi fabricated by SPS provide valuable insight into the optimization of sintering and post processing treatments for advanced functional applications.

# 1. Introduction

NiTi is known for its good superelasticity and shape memory properties. It offers significant recoverable deformation. Equiatomic NiTi well known for its high superelasticity, high damping capacity [1,2], better corrosion resistance and high biocompatibility. NiTi with excellent functional and mechanical properties[3–7] finds many applications in the biomedical, aerospace and defense sector. In most cases these SMA components are small and will likely get smaller in size in near future and pose a challenge for NiTi manufacturing. Manufacturing NiTi by conventional casting required remelting to maintain homogeneity. Oxygen contamination and machining are another challenge before final product is available for the use. Thus, different processing routs are preferred and explored for industrial scale use with little or no scope of machining of the alloy [8–10].

Recently, Spark plasma sintering of NiTi alloy is gaining interest in the scientific research community [11]. Spark plasma sintering is a powder consolidation process that makes use of pulsed electric current and compression stresses rapidly densify powders. When compared to other conventional powder metallurgy processes, SPS have advantage of higher heating rates which are known to exceed hundreds of °C per minute [12]. General time for sintering is in minutes which reduces production time and energy consumption. Lower temperature of sintering also helps to sustain the microstructures which are generally lost during conventional furnace sintering at high temperatures. This is helpful in retaining nanostructured grains and enhanced mechanical as well as functional properties. High density with low porosity is easily achievable with SPS and allow to process ceramics composites and other difficult to sinter materials [9].

Numerous studies have employed elemental Ni and Ti powders in the SPS to synthesis NiTi alloy[13–16]. However, this approach presents several inherent challenges. Ti powder exhibits high affinity for oxygen which promotes the formation of undesirable secondary phases such as $Ti_4Ni_2O_x$, $TiO_2$, and TiC precipitates in the final material. The presence of oxygen also stabilizes brittle intermetallic compounds ($Ti_2Ni$) which has detrimental effect on mechanical properties and local heterogeneities in functional and structural properties. Furthermore, even slight deviation in Ni and Ti powder mixture composition can lead into significant variations in transformation temperature, microstructural evolution and mechanical behavior [17–19]. This sensitivity complicates and prohibits the use of Ni and Ti powders for NiTi fabrication via SPS.

Recently, the use of pre alloyed NiTi powders in SPS has gained significance attention within the research community. Samal et al[20] used NiTi powder for SPS at 900 °C and produces near net shape NiTi components without compromising on shape memory behavior. The SPS component exhibit SME with bending recovery of 2.5 % strain. Another work of Samal et al[21] investigates the tribological and structural investigation of SPS NiTi samples subjected to aging temperatures of 350 , 450 and 550 °C. The low temperature annealing resulted in r phase transformation with enhanced scratch resistance and mechanical properties. Samal et al[22] , also did the SPS of NiTi in the temperature range of 900 °C -1150 °C in two step SPS process. It was found that SPS at 1150 resulted in densification upto 99.8% as evaluated from the surface. Bending test in temperature range of 25 °C – 100 °C exhibit elastic strain close to 4% in bending test. Annealing at 500 °C resulted in R phase transformation as well as sharp transformation temperature peaks in DSC which were absent in SPS only samples. additionally, Těhan et al [23] extended the study by including precipitation of the SPS samples and found that the functional and microstructural properties of the SPS samples is strongly influenced by secondary phases such as $Ni_4Ti_3$, $NiTi_2$ and $Ti_4Ni_2O_x$.

Shearwood et al[24] used TiNi nano powder (~50 nm) for SPS and sintered at 700 °C – 1000 °C . low temperature SPS samples showed high porosity and shape memory effect while high temperature SPS samples showed extensive oxidation and loss of shape memory effect. $NiTi_2$ and $Ni_3Ti$ were also observed in the high temperature SPS samples. Raffort et al[25]. compared the nanoindentation and uniaxial testing results of SPS with commercial NiTi. The SPS samples demonstrated superior superelastic properties in both single and multicycle nanoindentation. However, In the above-mentioned work, no one has explored the effect of aging treatment (both qualitatively or quantitively), which is an effective method to enhance local functional properties (evaluated by multicycle nanoindentation) and scratch behavior of NiTi. Despite being an effective fabrication process for NiTi, the studies involving the evaluation of functional behavior at local scale for SPS fabricated NiTi largely remained unexplored.

The surface response of NiTi shape memory alloys, including scratch behaviour, and recovery under repeated contact, largely determines their performance in biomedical, aerospace and actuator applications. Nanoindentation for assessing mechanical and functional response of NiTi at small scale is widely accepted and several studies have been done in attempts to evaluate functional properties of NiTi by using nanoindentation [26–31] . It allow to measure local properties such as recovered depth, recovery ratio and multicycle response [26,32] . Most of these studies have shown the prominent effect of grain orientation on load depth curve for NiTi [28,33–35]. Recently multicycle nanoindentation is used to evaluate recovered depth, unrecovered depth and recovery ratio and dissipated energy[32] . Additionally, the rate of loading unloading, temperature and indenter tip shape as well as size effect are well studied parameters which effect the functional fatigue of NiTi.

This work investigates the influence of sintering temperature, annealing and aging on the microscale superelasticity and scratch behavior of SPS-processed NiTi alloys using cyclic nanoindentation and nanoscratch testing.

The performance is compared with the commercially available NiTi alloy. The study highlights the combined effect of different sintering temperatures with annealing as well as aging treatment on the microstructure, pores morphology and transformation temperature evolution of SPS samples. The objective of this research is to provide a comprehensive understanding of the effect of different sintering temperatures and heat treatments on local functional properties of SPS samples and validate nanoindentation as reliable, fast as well as non- destructive method for characterization of functional properties.

## 2. Materials and Methods

### 2.1 Materials

The powders of NiTi (50 at%, 99.5% purity) were purchased from American Elements (AE), USA Equiatomic NiTi powder is selected for SPS (Fig. 1a,b). Fig. 1c shows the particle size distribution indicating average particle size 56 ± 10 μm of gas atomized NiTi powder and subjected to compaction by the SPS technique. DSC (Fig. 1d) shows the transformation peak below the room temperature and mostly austenite.

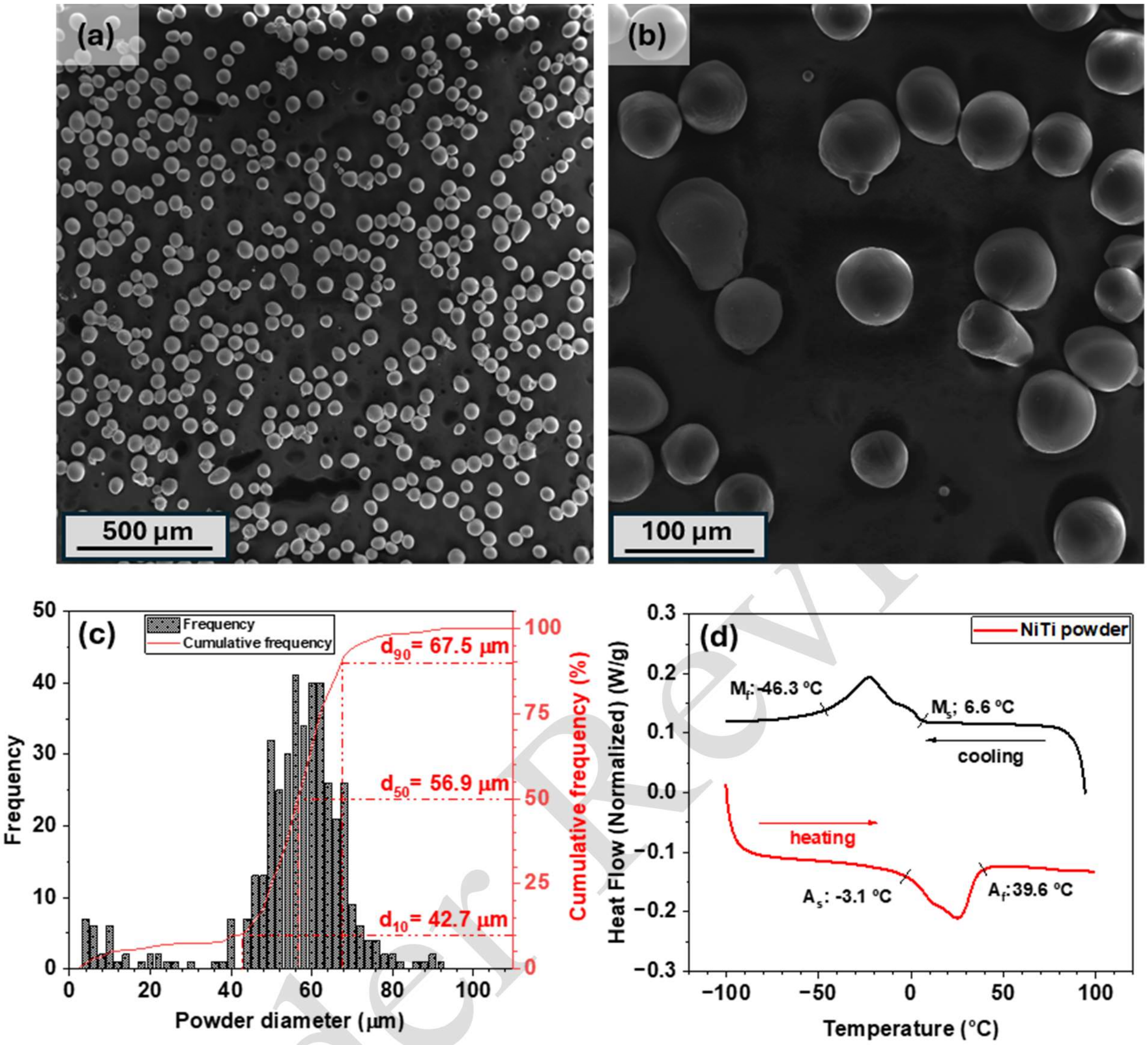

Fig. 1 SEM image of NiTi powder at (a) 100x and (b) 500x magnification. (c) Powder size distribution and (d) DSC of NiTi powder

## 2.2 Fabrication of NiTi by SPS

Spark plasma sintering (SPS) was employed for compacting NiTi powder into a bulk alloy under a constant applied load of 50 MPa at 4 different sintering temperatures (Fig. 2b). The powders are first compacted in a graphite die with a diameter of 50 mm and a thickness of 30 mm prior to consolidation. Four samples were fabricated at different sintering temperatures (900 °C, 1050 °C, 1100 °C, and 1150 °C) under a constant uniaxial pressure of 50 MPa. The compaction was carried out in a graphite mold using SPS equipment, as illustrated schematically in (Fig. 2a). An electric pulse generated localized heating between particles, facilitating neck formation by interparticle bonding at different sintering temperatures (Fig. 2b).

The consolidation process was performed using a Dr.sinter™ 1030 system, which operates through high-temperature plasma generated by a pulsed DC current (2.7 ms pulse duration, 1–3 V, and 1000–2000 A). The SPS process, shown in Fig. 2 can be divided into four distinct segments.

In Segment I, the powder ramped from room temperature (RT) to 300 °C and subsequently ramped to 700 °C at a rate of 10 °C/min. During this stage, particle rearrangement occurs under an applied load, facilitating initial compaction. In Segment II, the heating rate was lowered to 5 °C/min, and the temperature was further increased to the selected sintering temperature in the range of 900–1150 °C. At this stage, both localized deformation at particle contacts and bulk deformation along with diffusion bonding take place, thus, enhancing densification.

Segment III involved dwelling at the selected sintering temperature and pressure constant for 600 s, during which mass transport mechanisms such as diffusion become dominant, leading to further densification neck formation and bonding. Segments I and III were identical for all samples, whereas Segment II varied depending on the selected sintering temperature. This variation influences the extent of localized and bulk deformation and plays a critical role in controlling the overall sintering efficiency and final microstructure.

In Segment IV, after completion of the sintering cycle, the applied load gradually lowered to 3kN over a period of 10 minutes. The samples were then allowed to cool naturally to room temperature under vacuum conditions. To ensure reproducibility, five samples were prepared at each sintering temperature for further testing and evaluation.

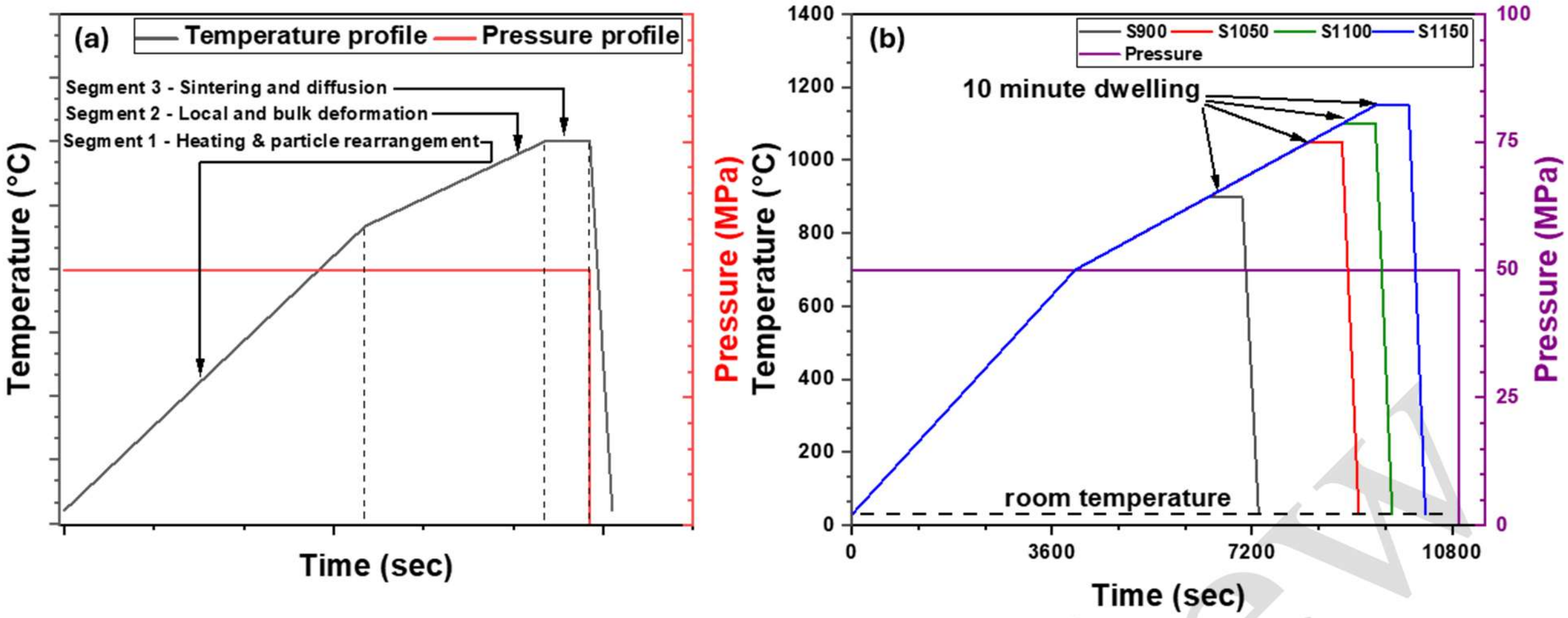

Fig. 2 (a)SPS schematics for the compaction of NiTi powder, (b) sintering profile for different temperatures.

Post-sintering annealing was carried out at 500 °C for 1 hour in an induction furnace, followed by furnace cooling. Then the specimens were wire cut from the center of sample of dimensions of 5 mm × 25 mm × 2 mm in such a way that normal of the flat surface was along the loading direction of SPS.

Subsequently, stress-assisted aging was performed on specimens with dimensions of 5 mm × 25 mm × 2 mm. A tensile load of 15 MPa was applied and maintained during the treatment, while the samples were annealed at 350 °C for 30 minutes. Annealing and post annealing aging treatment is also done on the commercially available NiTi bulk specimens for comparative analysis. The complete processing route for SPS of NiTi including annealing and aging treatment is presented in Fig. 3.

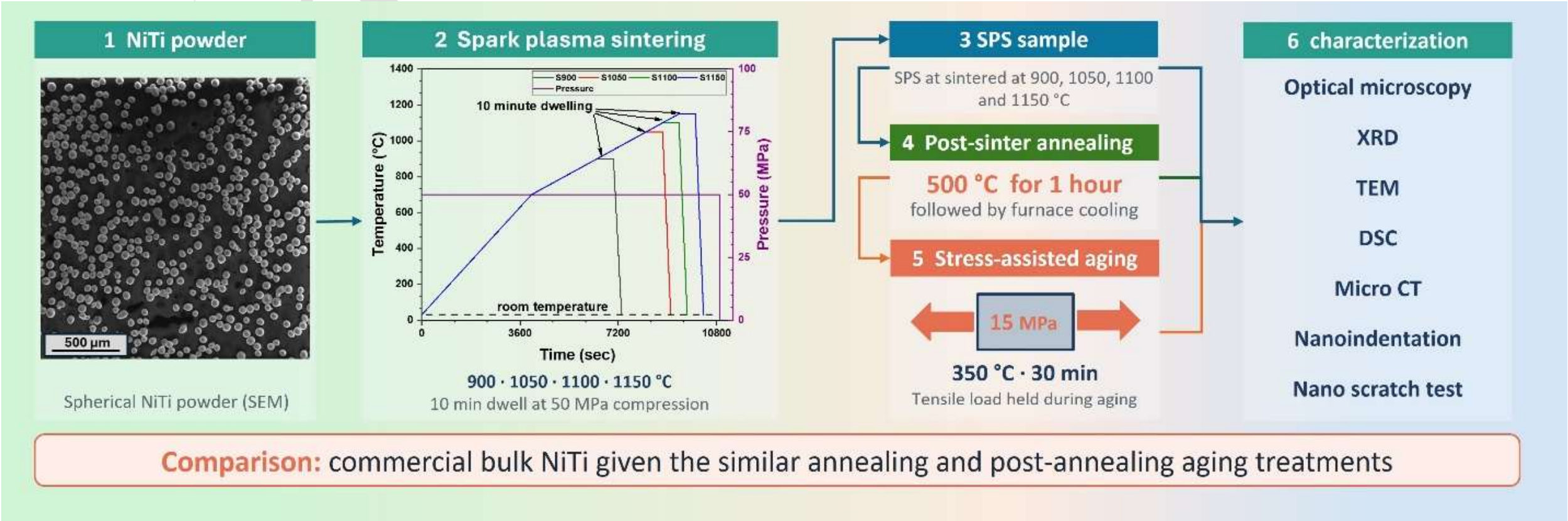

Fig. 3 Complete processing route for SPS of NiTi including annealing and aging treatment.

Hereafter, the commercial samples with heat treatments as well as samples subjected to SPS, post anneal SPS and aging of post annealed SPS samples were given names as below in Table 1.

Table 1. SPS sample nomenclature based on the sintering profile and heat treatment.

| S.No. | Sample condition | Nomenclature |
| --- | --- | --- |
| 1 | SPS at 900°C | S900 |
| 2 | SPS at 1050°C | S1050 |
| 3 | SPS at 1100°C | S1100 |
| 4 | SPS at 1150°C | S1150 |
| 5 | SPS at 900°C + annealing at 500°C | SA900 |
| 6 | SPS at 1050°C + annealing at 500°C | SA1050 |
| 7 | SPS at 1100°C + annealing at 500°C | SA1100 |
| 8 | SPS at 1150°C + annealing at 500°C | SA1150 |
| 9 | SPS at 900°C + annealing at 500°C + aging at 350°C for 30 minutes | SAA900 |
| 10 | SPS at 1050°C + annealing at 500°C + aging at 350°C for 30 minutes | SAA1050 |
| 11 | SPS at 1100°C + annealing at 500°C + aging at 350°C for 30 minutes | SAA1100 |
| 12 | SPS at 1150°C + annealing at 500°C + aging at 350°C for 30 minutes | SAA1150 |
| 13 | Commercial NiTi annealed at 900°C | A |
| 14 | Commercial NiTi annealed at 900°C+ aging at 350°C for 30 minutes | AA-350 |

The primary objective of stress-assisted aging was to promote the formation of $Ni_4Ti_3$ precipitates, which play a crucial role in enhancing the functional properties of SPS-processed NiTi alloys.

## 2.3 Characterization methods

After the SPS processing, annealing and ageing heat treatment. samples of dimension 3mm x 3mm x 2mm were wire cut for further investigation. Samples with mirror finish were obtained by following the standard technique of metallography sample preparation. Samples were grounded with SiC papers up to P1200 grit followed by polishing with diamond suspension with particle size of 9 µm, 6 µm and 1 µm. Finally, vibro polishing was implemented with colloidal silica suspension with average particle size of 0.04 µm for 8 hrs.

Optical microscopy was done at 500x magnification using Keyence optical microscope. The microstructures of the powder FEI Quanta 3D dual Beam SEM system (thermos fisher Scientific,

Burno Czech Republic). Powder size distribution is calculated using Image J software. SEM was performed to evaluate various microstructural features. XRD was done using PANalytical X’pert pro X ray diffractometer (malvern UK) with Co K $\alpha$ radiation ($\lambda = 1.78$ Å) over 2 $\theta$ range of 10°–160° with a step size of 0.05°

Thin TEM lamella was cut from subsurface by focused ion beam using FEI Quanta 3D FIB-SEM microscope. TEM observations were carried out using FEI Tecnai TF20 X-twin field emission gun microscope operated at 200 kV.

X ray diffraction (XRD) was performed using X’Pert Pro-PANalytical powder diffractometer with Co K$\alpha$ radiation doublet configured with Bragg–Brentano geometry. A line focus source was employed, with 1 mm divergence slit and 2 mm width mask and an X’Celerator position-sensitive detector. The measurements were collected in the $2\theta$ range between 35° to 100°. The patterns were analysed by X’Pert HighScore Plus software and SmartLab Studio II with access to the PDF4 database to perform phase identification. Additionally, Rietveld refinement was carried out using Topas software to quantify the phase fractions and to obtain refined lattice parameters of the crystalline phases.

DSC measurements were performed using DSC25 instruments **(**from TA instruments, new castle, DE, USA). 15 mg of samples were kept in aluminum pan and analyzed over a temperature range of -100 to 100 °C keeping heating rate of 5K/min. total of 5 cycles were run but here only the $5^{th}$ cycle is presented in the manuscript.

Spatial distribution of pores in SPS samples was qualitatively and quantitively analyzed using zesis metrotom 800 x ray micro computed tomography (μ-CT). operating on the energy of 140 KV and current of 150 μA with high energy filters. Averaging frames of 5 and angular range of 360° and step size of 0.12°. The camera binning factor was kept 2 and the pixel size was 8.735 µm using 0.4X optics. The exposure time was kept 1 second. The setup maintained the spatial resolution of 5 μm/ pixel allowing detailed examination of SPS voids and structures. The reconstructed data is analyzed using dragonfly to calculate the sphericity, void volume and pores size distribution for the volume of 600 x 600 x 100 μm.

Cyclic harmonic indentation (CHI) is one of the best available methods for characterizing localized superelastic effect from surface where conventional testing methods are not feasible due to exceptionally small specimen size. CHI was employed using conospherical indenter with a diameter of 5 μm performing sinusoidal loading unloading cycles at fixed location. A spatial resolution 15 μm was maintained while conducting measurements at 16 different points at room temperature conditions. CHI was performed in force-controlled mode with load varying between 1mN and 20mN (Fig. 4a). The cyclic frequency was maintained at 1 Hz. Recovered depth total depth and accumulated unrecovered depth along with hysteresis is calculated for $1^{st}$, $2^{nd}$, $10^{th}$, $50^{th}$, $100^{th}$, $150^{th}$, and $200^{th}$ cycle (Fig. 4a, b).

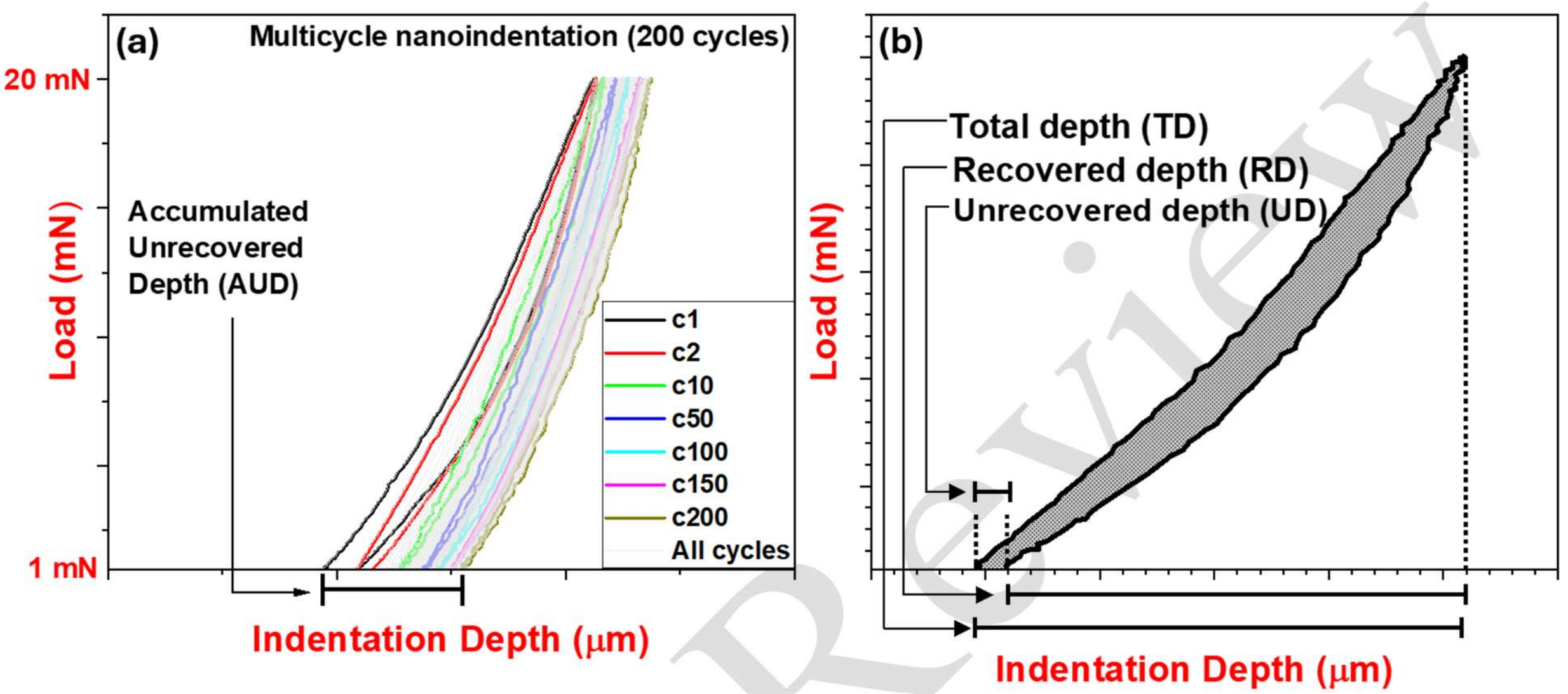

Fig. 4 Schematic of multicycle nanoindentation. (a) Definition of accumulated unrecovered depth and (b) recovered depth, unrecovered depth as well as total depth in 200 load-indentation depth cycles.

For giving one test point of multicycle nanoindentation.

$TD_n = RD_n + UD_n$ (at 20 mN), here n is the number of cycle (upto 200) and

$AUD = UD_0 + UD_1 + UD_2 + UD_3 + UD_4 + \ldots\ldots + UD_{200}$ (at 1 mN).

The UD is calculated as,

$UD_n$ = maximum depth (at 20 mN) - recovered depth (at 1mN) for $n^{th}$ cycle.

This approach ensured that individual indentation responses were not affected by neighboring indents, thereby enabling reliable assessment of functional behavior.

Progressive load scratch test was performed with maximum load of 20 mN using berkovich tip in femto tool setup. The indenter is kept stationary and perpendicular to the sample surface while the sample is moved along the vertical axis. It consists of 3 passes in which first part records the surface topography with max load of 0.05 mN. In Second pass, the load gradually increases along the 23 μm long scratch path and reaches to the maximum load of 20 mN. The final third pass records the topography of the scratched path. test was performed 20 times on each specimen on the region free from surface pores and any other surface defects to keep the test unbiased (Fig. 5a).

Scratch depth and residual depts were compared across all the specimens to evaluate elastic recovery (Fig. 5b) and coefficient of friction of the sample when subjected to sharp edge indentation. Scratch morphology and post scratch analysis are done using Keyence optical microscope.

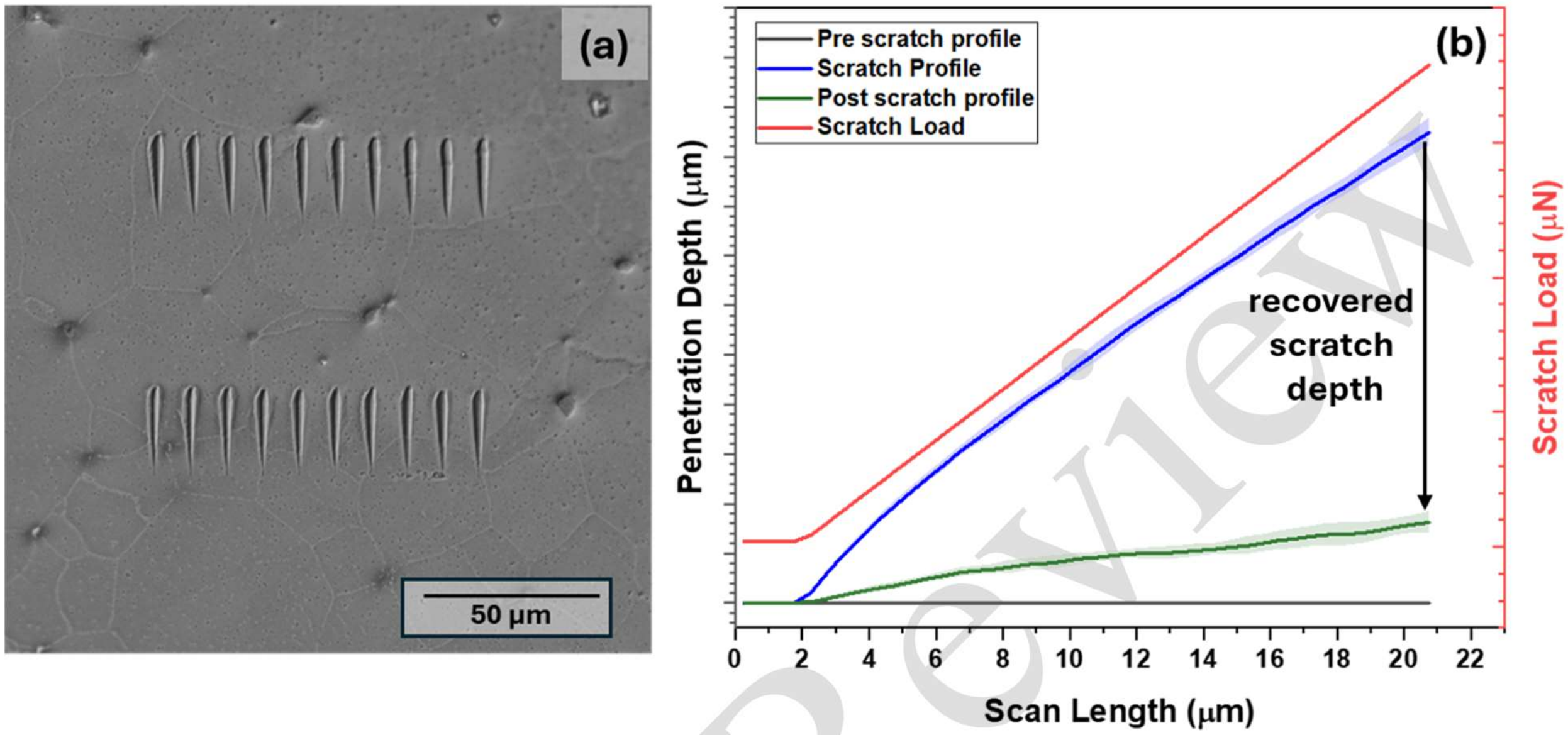

Fig. 5 (a) Scratch morphology and (b) progressive scratch test load schematics for SPS samples.

The results and discussion of systematic investigation of the SPS samples are presented in the next section.

## 3. Results and discussion

### 3.1 Microstructural characterization

As seen in the Fig. 6a, the S900 shows powder particles start forming necking after diffusion. The SPS temperature of 900 °C is not sufficient and causing insufficient diffusion and necking formation. S900 shows necking formation between the particles, however the shape and size of particles are not changing much. Low temperature of SPS results in large, interconnected and irregular shaped pores with small necks.

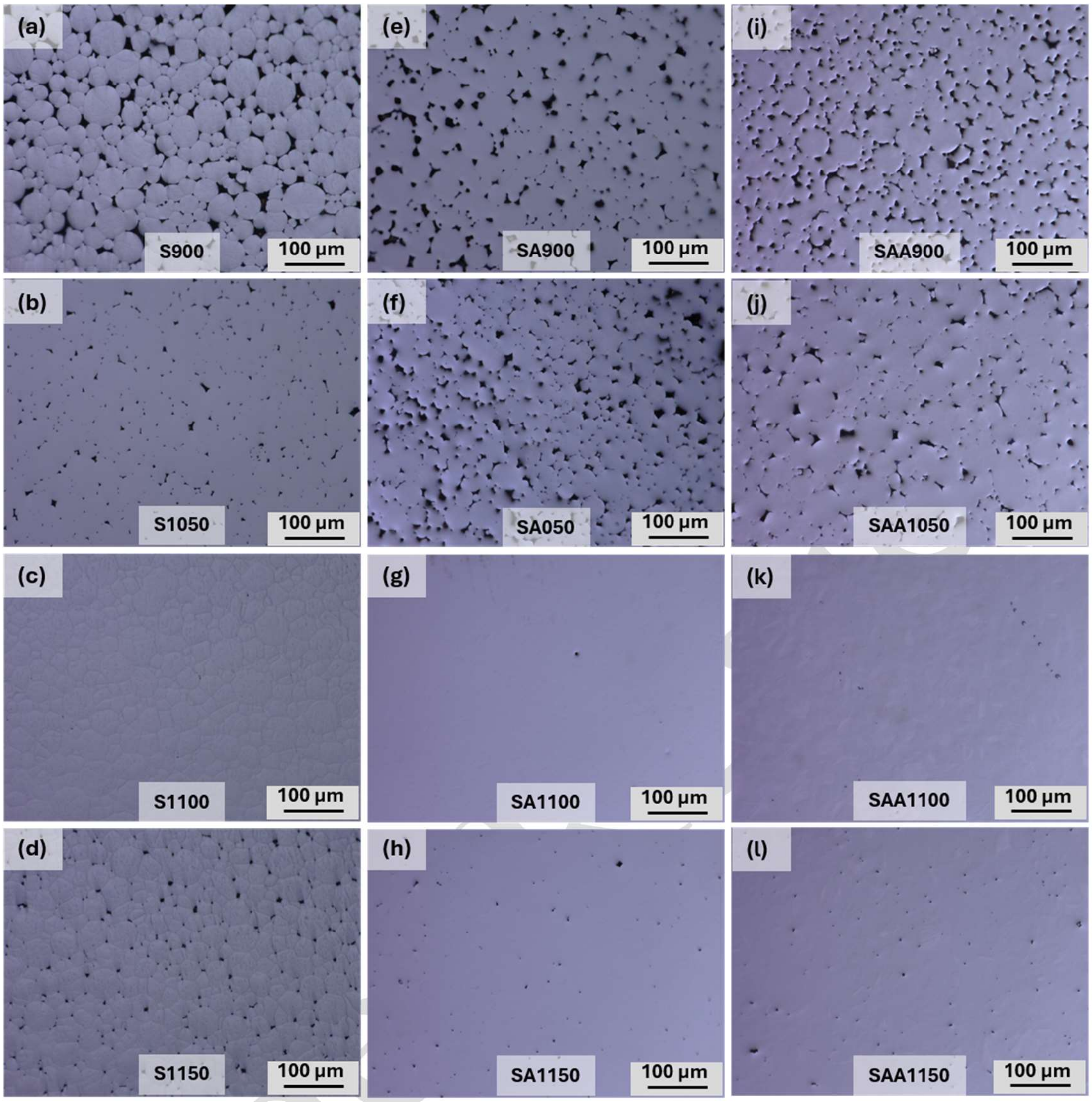

Fig. 6 optical microstructure of all the SPS samples (a-d) post annealed SPS samples (e-h) and after aging the post annealed SPS (i-l) specimens.

S1050 (Fig. 6b) also shows comparatively bigger necks with necks collapsing into each other. However, the shape and size of particles do not change much. Pores show comparatively lesser sharp edges but remained irregular in shape. S1100 (Fig. 6c) shows grain boundaries with small and round pores at the grain boundary junctions. Pores are rounder and shrunken in size when compared to S900 and S1050. S1150 (Fig. 6d) has visually least/no pores on the surface. 1150°C is closer to melting point of NiTi, here plastic deformation dominates and results in pore mitigation on the surface. Annealing and aging have minor changes on the surface of SPS samples (Fig. 6e-h and Fig. 6i-l). The surface looks relatively smooth with rounded pores.

Since the sintering time is same for all the specimens, thus temperature is directly related to the different sintering processes occurring in the material. at lower temperatures of sintering, particle rearrangements and plastic deformation at the particle contact occur with limited diffusion. Whereas diffusion (grain boundary, lattice and vacancy diffusion) dominates at intermediate/high sintering temperatures resulting in pore migration, pore spheroidization and enhanced densification[36] . The particle diffuses at high temperature to form grain and grain boundaries. Since powder particles on the sample surface can reduce the total surface energy more efficiently, thus enabling the complete densification superficially at higher temperatures of sintering [37].

When annealing temperature is near the recrystallization temperature, it certainly affects the pore morphology. However, ageing is well below the recrystallization temperature has no significant effect on pore morphology but more effect on the microstructure and functional properties. Similar results have been observed by Liu et al. [38]. The main motivation of short duration aging is to induce the precipitates and enhance functional properties. However, prominent effect of annealing and aging temperature is more on pore morphology and functional properties of SPS samples respectively, which are discussed later in the results and discussion section.

## 3.1 XRD analysis

The Fig. 7 presents the XRD patterns of the virgin NiTi powder with all SPS consolidated specimens. The diffraction patterns indicate that the phase composition remains largely the same after SPS processing. Austenite phase being the dominant phase in all the specimens at room temperature/ temperature during other experimentations. also, it is not possible to draw any definitive conclusion regarding the precipitate volume fractions and distribution within the microstructure based solely from XRD data.

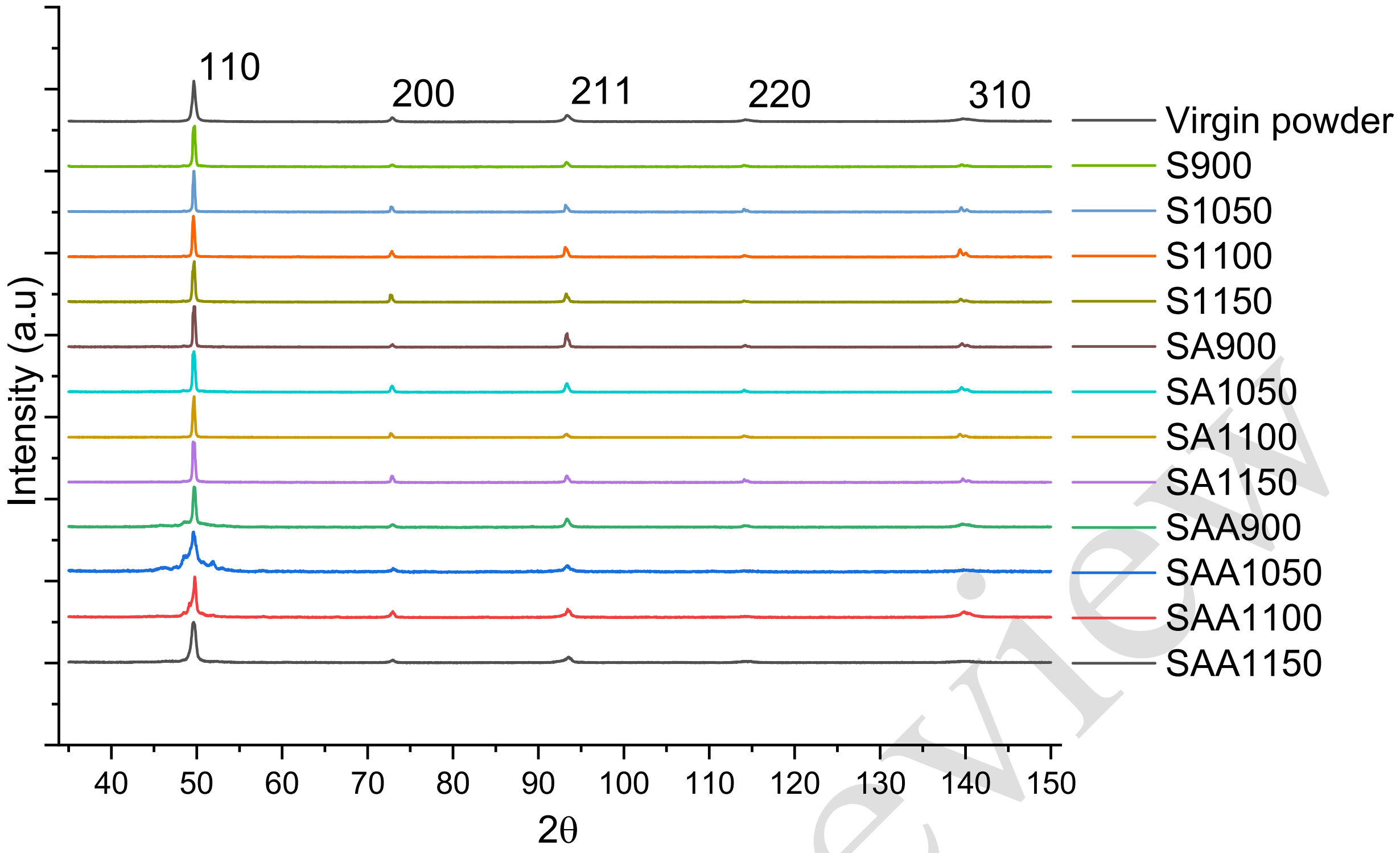

Fig. 7 X-ray diffraction patterns for SPS samples and NiTi powder indicating mostly austenite phase at room temperature.

No significant peak broadening or peak shift is observed in the SPS processed samples relative to virgin NiTi powder (Fig. 7 and Fig. A 1). Minor variation in the peak can be attributed to instrumental error and slight compositional changes (due to precipitate formation). but this doesn’t mean localized stresses are equal to bulk internal stresses of the material. SPS induced stress gradients such as thermal stress gradients, stress gradients due to inhomogeneous densification and non-uniform pores have significant effect on the sintered material [37,39–41] . Combined effects of these stresses may result in localized and heterogeneous stresses in the material which may not be detected by XRD, however their effect is visible in DSC results.

## 3.2 Porosity and Pore morphology

A trend of decreasing porosity with increasing sintering temperature is observed in S900, S1050 and S1100 (in Fig. 8 and Fig. 10). The S1100 shows considerable pore volume shrinkage to 1.22% which is observed in liquid phase sintering and results in densification. Further increasing the temperature result in pore swelling and increased porosity to 2.3% as observed in the S1150 (Fig. 8 and Fig. 10)

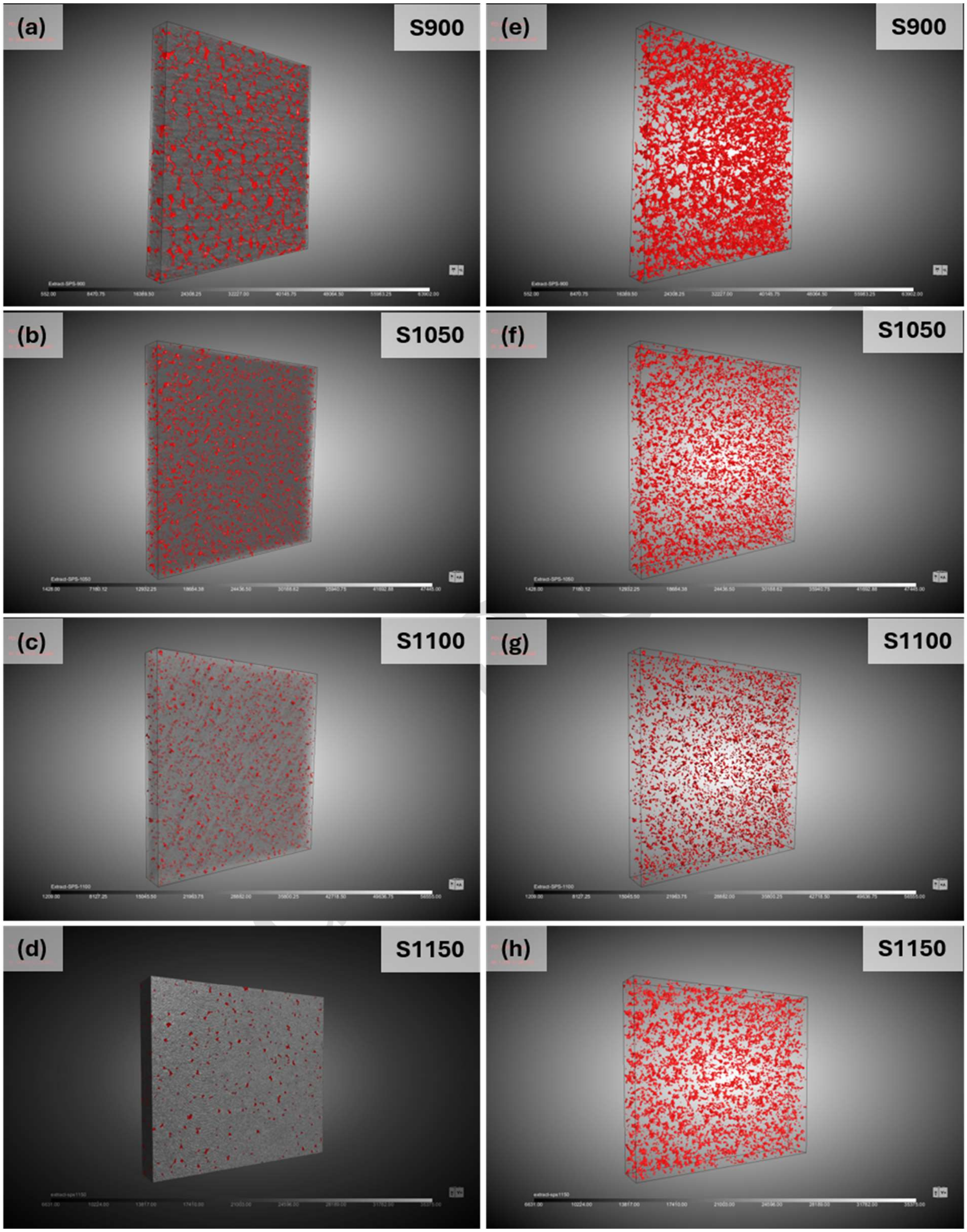

Fig. 8 Micro CT scan (3D reconstructed images)of SPS samples (a-d) pores on the surface and (e-h) in the bulk.

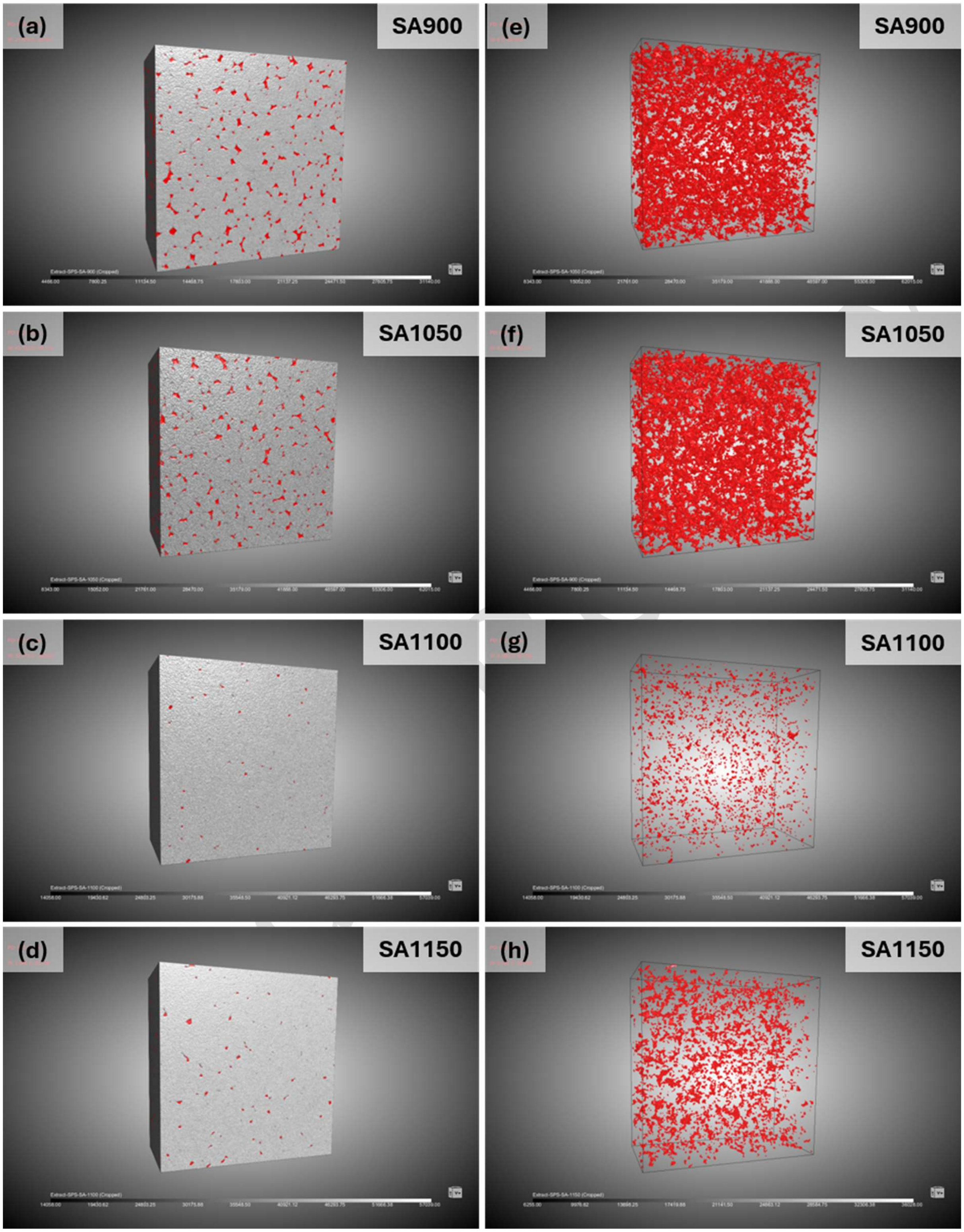

Fig. 9. Micro CT scan (3D reconstructed images) of post annealed SPS samples (a-d) pores on the surface and (e-h) in the bulk.

Similar trend is observed in the post annealed SPS samples with lower porosity when compared to the SPS counterparts (Fig. 9 and Fig. 10). Annealing at 500 °C results into diffusion assisted pore shrinkage and growth of interparticle necks which causes enhanced densification and lower porosity in post annealed SPS samples when compared to SPS counterparts. Enhanced densification is observed in SA1100 with 0.24% porosity and further increasing porosity to 0.86% in SA1150 (Fig. 9 and Fig. 10).

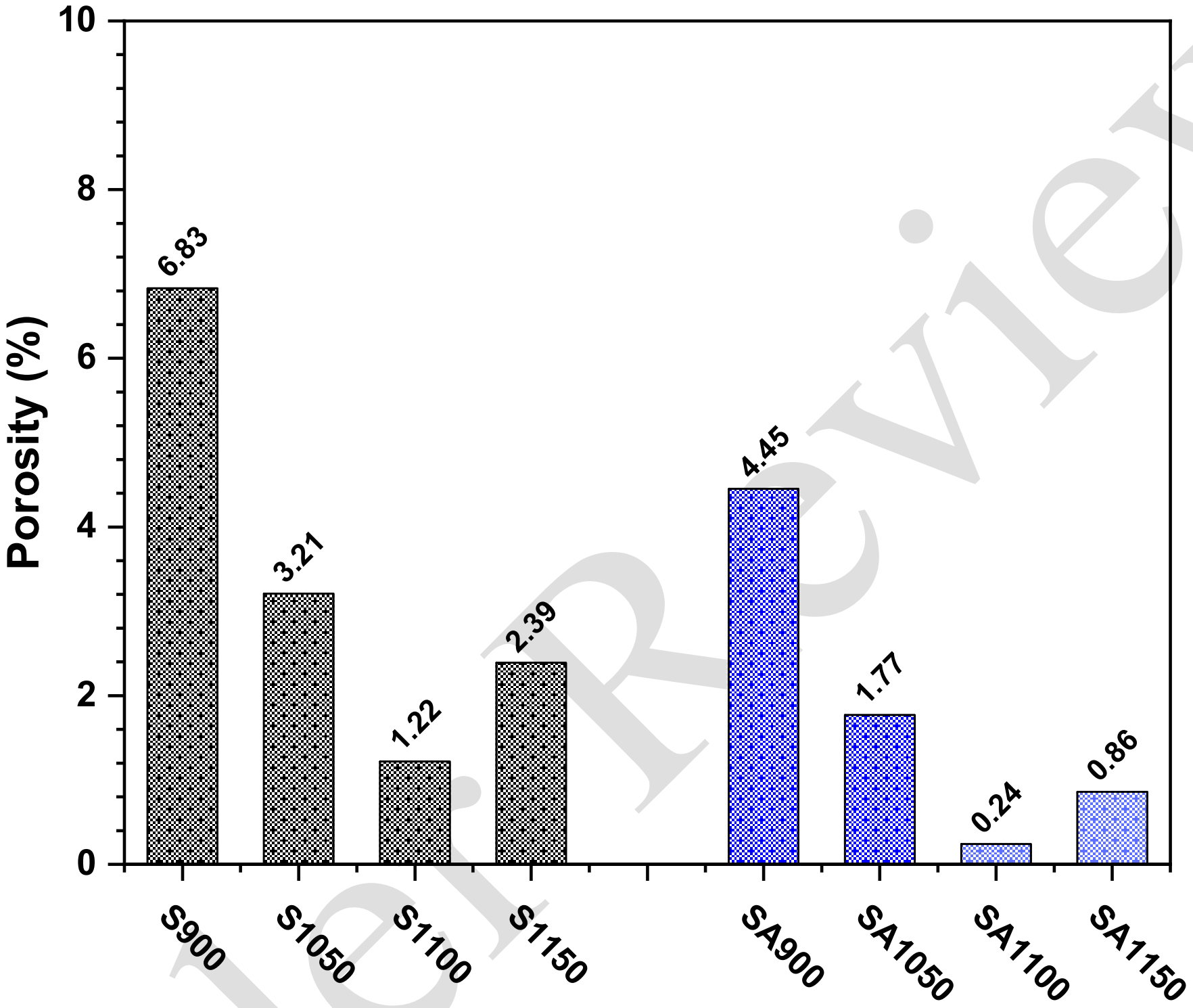

Fig. 10 Porosity in the SPS and post annealed SPS samples.

The number of pores as well as pore size can increase or decrease during the sintering process and lot depend on sintering duration, sintering temperature as well as sintering time. In case of insoluble gas or air, the pores act as pressurized balloons which resist densification. At very high temperature of sintering (nearing melting point), the pressure of gas increases and is comparable to the sintering forces thus resulting in the swelling of pores. Even the grain growth at higher temperatures also encourages the merger of residual pores thereby increasing pore size. However, pores near free surface escape or disappear due to higher surface energy and faster diffusion rates[42]. Similar results have been observed in the SPS processed copper [43] and titanium alloys[44–46] when subjected to high sintering temperatures.

ESD and sphericity are key parameters to understand the pore morphology. The statistical data gathered from μ-CT regarding pores is sufficiently large (Fig. 8 and Fig. 9). Thus, interpreting results from mean and average values can result in misinformation. Here violin charts are used with quartile, showing altogether the distribution along with the median value.

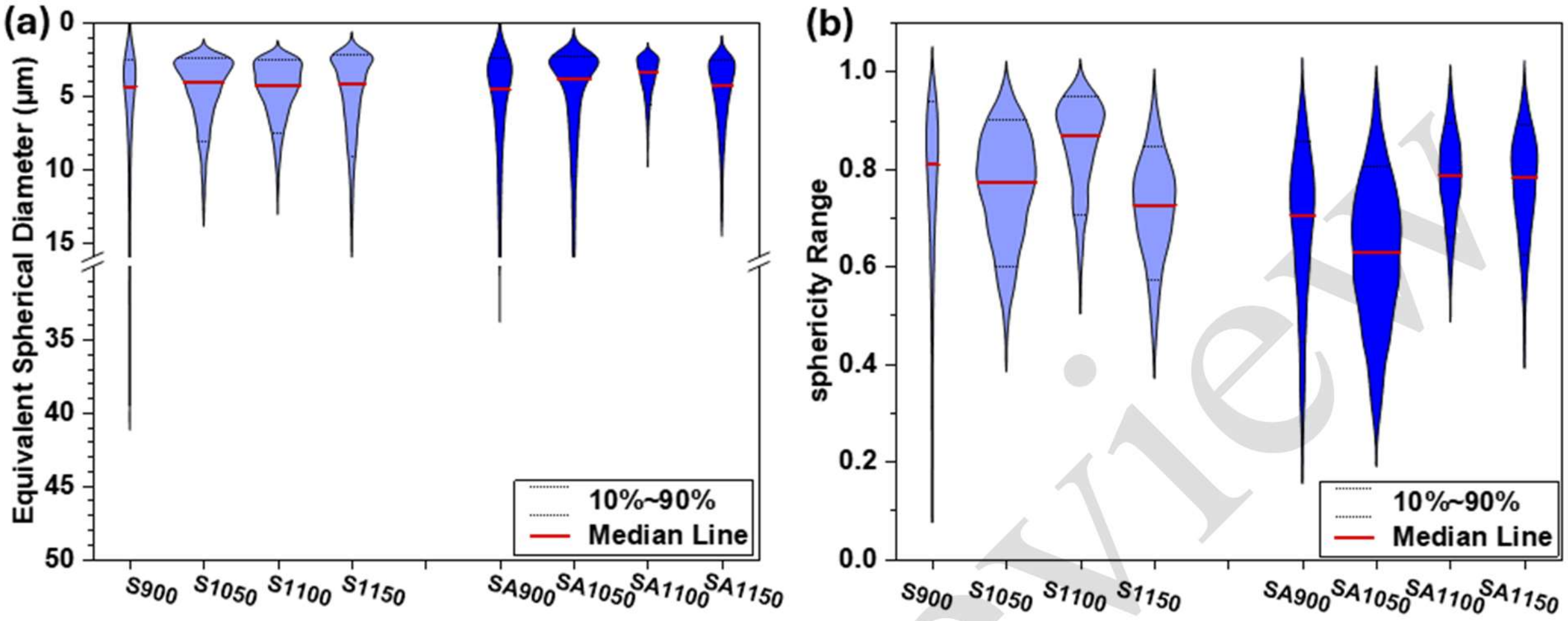

Fig. 11 ESD and sphericity range for SPS and post annealed SPS samples.

S900 and shows wide range of ESD (~42 μm) and sphericity (~0.1) indicating poor as well as non-uniform densification (Fig. 11). Even SA900 does not show any significant improvement (EDS~35, sphericity~0.2) in the pore morphology when compared to S900. On other hand, Small, rounded and disconnected pores were observed in S1100 and S1150 specimens. Small ESD (~12) and high sphericity (~0.5) in SA1100 as well as SA1150 specimens resulting in enhanced densification (Fig. 11). However, S1150 and SA1150 show comparatively higher EDS as well as lower sphericity when compared with S1100 and SA1100 respectively. The aging temperature of 350 °C is well below the recrystallization temperature of NiTi and the short duration of 30 minutes narrows down the possibility to further have any effect on the pores size, thus not included here in the results.

Small ESD and high sphericity indicate enhanced densification and superior compaction with small, rounded and disconnected pores[47] . Whereas non uniform densification generates local stresses around pores[48] and also affects martensite transformations [49] . To mitigate the pore size and improve pore morphology, better strategy such as, tuning sintering duration and sintering temperature, tuning post sintering annealing treatment or use of bimodal powder [50] can be investigated.

### 3.3 TEM

TEM investigation shows the presence of $NiTi_2/Ti_4Ni_2O_x$ (Fig. 13e). It is explained that $NiTi_2/Ti_4Ni_2O_x$ have the same crystal structure as $NiTi_2$ can absorb oxygen and hydrogen without changing lattice parameters [51] in SPS and post annealed SPS samples [52]. After aging of post annealed SPS samples, $Ni_4Ti_3$ precipitates were observed (Fig. 12e,f and Fig. 13e,f). It was interesting to know that in SAA900, the coherent $Ni_4Ti_3$ found along the grain boundaries and large incoherent precipitates in grain interior. SAA1150 also shows inhomogeneous distribution of $Ni_4Ti_3$ precipitates in the NiTi matrix. whereas $NiTi_2$ is present in SA900 and S1150 specimens(Fig. 12a-d and Fig. 13a-d). The presence of inhomogeneous $Ni_4Ti_3$ precipitates in NiTi matrix indicates the microstructural inhomogeneities of the NiTi matrix in SAA1150 specimen and is expected to affect functional properties of NiTi.

The precipitation of $Ni_4Ti_3$ is predominantly related to the grain size local microstructural inhomogeneities and local stresses in the NiTi matrix [52,53] . Uniform stress as small as 2 MPa can result in homogeneous precipitation distribution ageing [19]. SPS process result in inhomogeneous stress due to large pores and thermal gradients. This disparity results and Ni% near particle boundaries and pores make particle boundaries as preferential site for nucleation of coherent precipitates. Although annealing at 500 °C helps in stress relieving, the local microstructural inhomogeneities such as pores (related local stresses) and $NiTi_2$ precipitates are still present which promote inhomogeneous precipitations. Based on the results of TEM, we can generalize that, inhomogeneous precipitation of $Ni_4Ti_3$ is closely related to grain size and inhomogeneous stress distribution in the material.

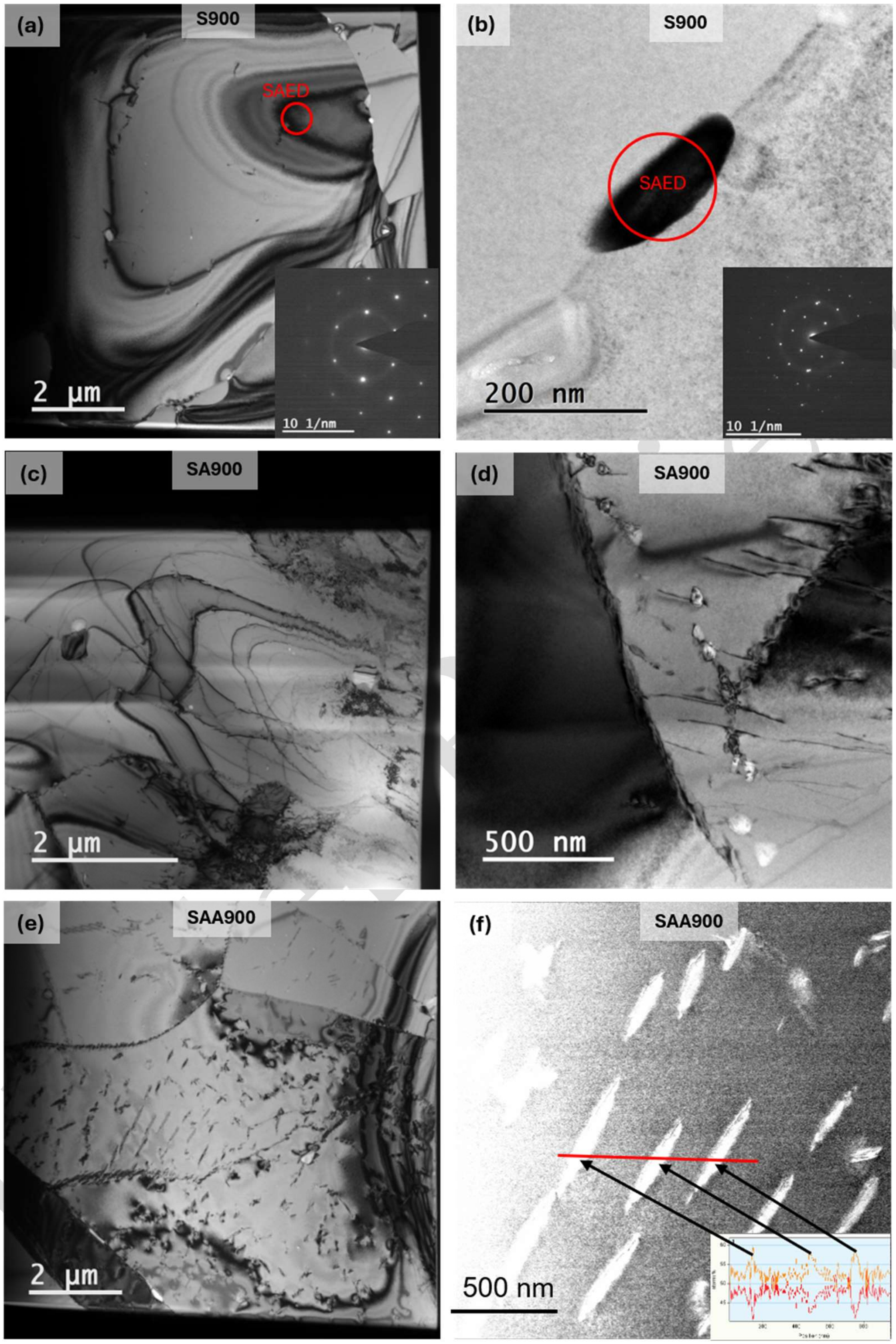

Fig. 12. (a) TEM lamella of S900, diffraction pattern shows austenite inside NiTi grains, (b) detail of grain boundary, diffraction pattern in the red-circled area corresponds to $Ti_2Ni/Ti_4Ni_2O_x$ phase, (c-d) SA900 contains austenite matrix and $Ti_2Ni/Ti_4Ni_2O_x$ phase on grain boundaries and (e-f) SAA900 sample contains mixture of small ~ 30nm and larger (up to ~ 500nm Ni-rich precipitates.

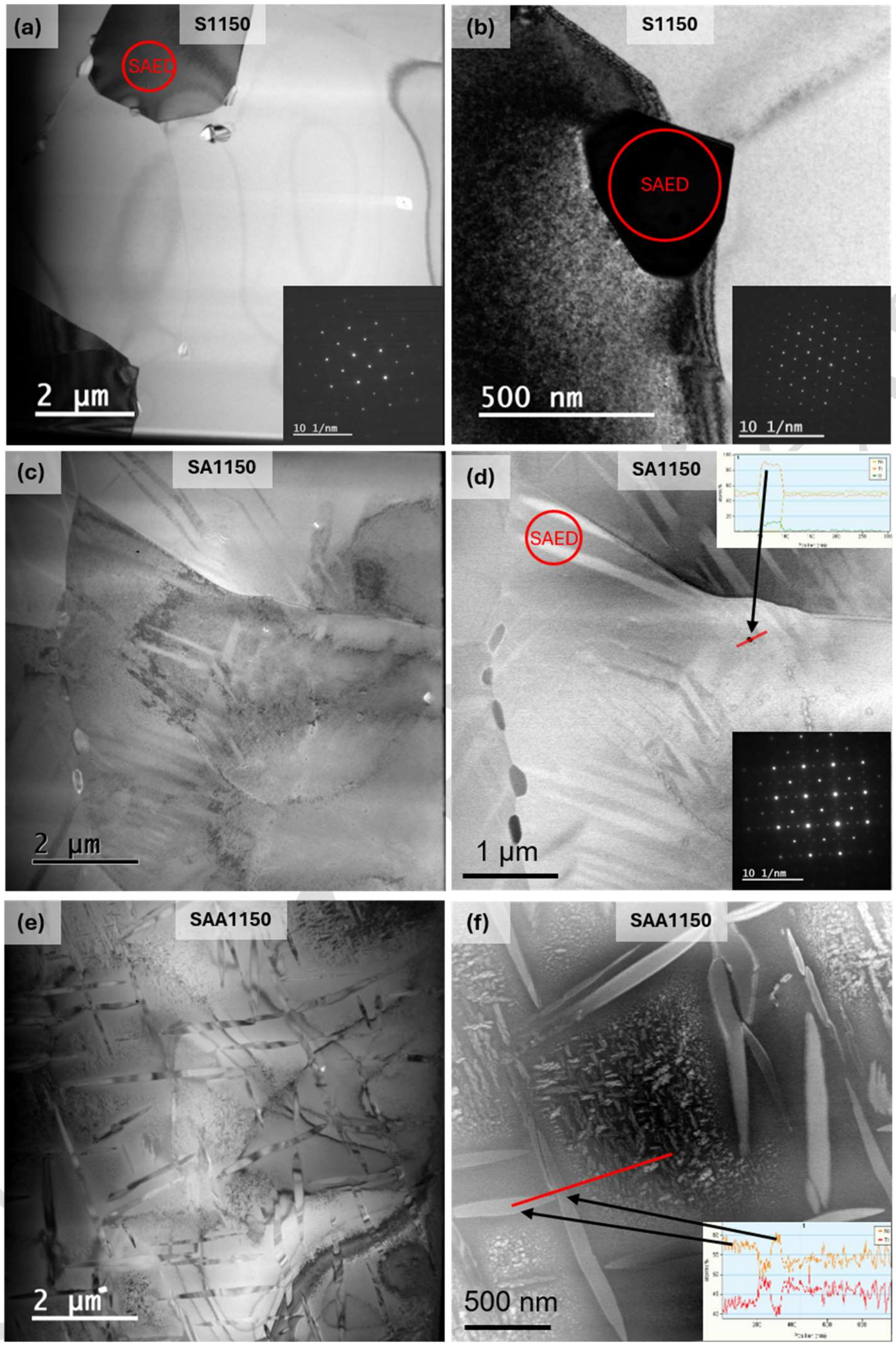

Fig. 13 (a) TEM lamella of only S1150, diffraction pattern shows austenite inside NiTI grains, (b) detail of grain boundary, diffraction pattern in the red-circled area corresponds to $Ti_2Ni/Ti_4Ni_2O_x$ phase, (c-d) SA1150 sample contains mixture of austenite and R-phase, $Ti_2Ni/Ti_4Ni_2O_x$ phase on grain boundaries was identified as well, moreover EDX reveals 30-50nm particle of partially oxidized Ti and (e-f) SAA1150 sample contains mixture of small ~ 30nm and large more than 2µm Ni-rich precipitates.

### 3.4 Thermal characterization of SPS samples

The transformation temperatures of the virgin powder, annealed powder and SPS samples were determined by differential scanning calorimetry (DSC) as shown in Fig. 14a. Virgin NiTi powder shows multi step transformation in forward and reverse transformation with broader peaks. Even after annealing the powder, the multi-step transformation is still observed with sharper peaks. DSC for S900 and S1050 shows broad range transformation peaks (Fig. 14b). Whereas S1100 as well as S1150 show visible and distinguishable transformation peaks with austenite finish (Af) temperature. Post annealed SPS samples (Fig. 14c) show good and sharp transformation peaks of martensite - austenite (M-A), austenite - R phase (A-R) and R phase - Austenite (R-A) transformations. On the other hand, aging in post annealed SPS samples results in broad but distinguishable peaks of phase transformation (Fig. 14d). SAA900 and SAA1050 show broad, multistep transformation peaks whereas SAA1100 and SAA1150 have comparatively sharper transformation peaks.

SPS of NiTi result in board and flattened transformation peak[21,23,49]. SPS processing develops localized and heterogeneous stresses around the non-uniform and large pores. Adding to that, the sample cools faster from the surface than the interior which creates thermal stress gradients[39,54] . The combined effects of these stresses suppress the martensite transformation and results in suppressed and broad transformation peaks in SPS samples[49] . SPS also affect the Ti% composition as $TiO_2$ layer on the NiTi powder particles is vaporized when high density pulsed electric current pass through the material during sintering process. thus, the consolidates SPS samples have overall Ni rich composition which resulting is minor shift in Af.

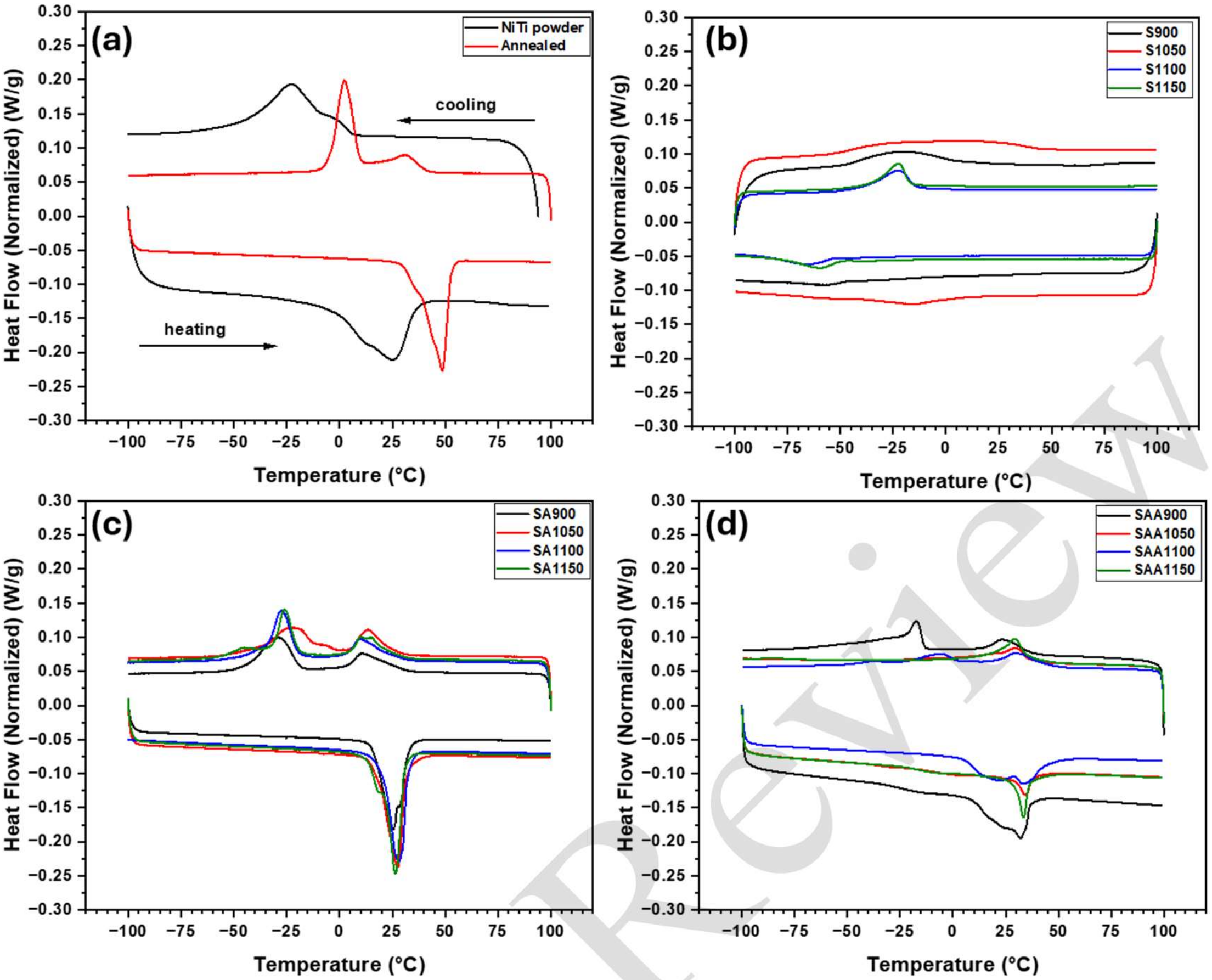

Fig. 14. DSC thermograms of (a) virgin and annealed NiTi powder, (b) SPS samples, (c) post annealed SPS samples and (d) aging of annealed SPS samples.

Annealing at 500 °C has greater impact on compaction, stress relieving (of stress gradients generated during SPS process) and homogenizing the material composition as well as internal stresses in the NiTi matrix [55] . Thus, sharp peaks of transformation are visible in post annealed SPS samples (Fig. 14c). All the SPS and post annealed SPS samples show the presence of $Ni_2Ti_3$ precipitates. This can be another reason for R phase transformation [56].

On the other hand, the aging of post annealed SPS samples have $Ni_4Ti_3$ precipitates (Fig. 12 and Fig. 13). As observed from the TEM, the coherent and incoherent $Ni_4Ti_3$ were developed in SAA900 as well as SAA1150. This causes redistribution of Ni atoms. The multi-step transformation peaks including R phase transformations have been observed in NiTi due to combined effect of precipitates and Ni redistribution [22,57,58] . Transformation temperatures for SPS, post annealed and aging after posting annealed SPS samples are evaluated by tangent-intersection method as presented in the Table 2 below.

Table 2. Transformation temperatures for virgin as well as annealed NiTi powder, SPS samples, post annealed SPS samples and aging of annealed SPS samples.

| Sample | $A_s$ | $A_p$ | $A_f$ | $R_s$ | $R_p$ | $R_f$ | $M_s$ | $M_p$ | $M_f$ |
|---|---|---|---|---|---|---|---|---|---|
| **NiTi powder** | -1.1 | 24.8 | 36.3 | - | - | - | 10.1 | -22.5 | -39.5 |
| **NiTi powder (ann)** | 29.3 | 48.6 | 53.2 | 41.3 | 31 | 10.2 | 10.2 | 2.4 | -7.4 |
| **S900** | -52.4 | -21.4 | 6.4 | - | - | - | -47 | -56 | |
| **S1050** | -56.9 | 2.4 | 50.8 | - | - | - | 4.2 | -17.8 | -37.1 |
| **S1100** | -42.3 | -22.5 | -14.0 | - | - | - | -54.6 | -65.2 | -88.7 |
| **S1150** | - | - | - | - | - | - | -49.4 | -59.9 | -73.6 |
| **SA900** | 14.8 | 25.3 | 34.3 | 32.6 | 10.2 | 5.1 | -18.2 | -29.8 | -46.1 |
| **SA1050** | 13.6 | 27.6 | 33.1 | 31.6 | 13.6 | 1.9 | -13.6 | -22.1 | -33.6 |
| **SA1100** | 17.5 | 28.4 | 35.5 | 32.5 | 10.2 | 0.4 | -18.4 | -27.5 | -34.7 |
| **SA1150** | 18.1 | 26.5 | 33.2 | 32.4 | 12.1 | 1.8 | -18.2 | -25.8 | -34.5 |
| **SAA900** | 9.2 | 31.7 | 42.6 | 16.2 | 23.4 | 38.7 | -10.9 | -17.3 | -25.1 |
| **SAA1050** | 29.2 | 35.1 | 43.7 | 18.9 | 29.2 | 37.5 | - | - | - |
| **SAA1100** | 28.8 | 33.9 | 47.4 | 22.6 | 30.2 | 46.2 | 0.6 | -6.2 | -18.1 |
| **SAA1150** | 27.3 | 33.5 | 45.4 | 14.7 | 29.4 | 42.7 | - | - | - |

There are detailed studies done on the multi-step transformations in Ni rich NiTi [57,59,60] . These studies broadly conclude the multistep transformation in Ni Rich NiTi alloy due to the combined effect of residual stress from work hardening, low temperature annealing range (200 °C -600 °C), heterogeneous distribution of Ni in the matrix, and precipitates formation (in grain interior as well as the near grain boundaries) affect the overlap or splitting of the transformation peaks.

### 3.5 Multicycle nano indentation of SPS samples

Cyclic nanoindentation is a recent and advanced technique to investigate the local functional properties of NiTi at nano scale, including subsurface response[26,29,61] . In present study, cyclic harmonic indentation test was performed using femto tools system. From this measurement, recovered depth per cycle and accumulated unrecovered depth were evaluated for $1^{st}$, $2^{nd}$, $10^{th}$, $50^{th}$, $100^{th}$, $150^{th}$, and $200^{th}$ cycle which is also compared with the results of commercially available NiTi samples. This methodology enables us to evaluate the evolution of functional fatigue when material undergoes local plastic deformation and stress-induced martensitic deformation simultaneously. Differentiating work hardening from stress induced martensitic (SIM) during nanoindentation is still a challenge for the researchers. However, in recent studies, the presence of retained SIM along with phase transformation domain (PTD), statistically stored dislocations (SSD) and geometrically necessary dislocations (GND) in different zones were observed underneath the spherical indenter in superelastic NiTi during multicycle nanoindentation [30].

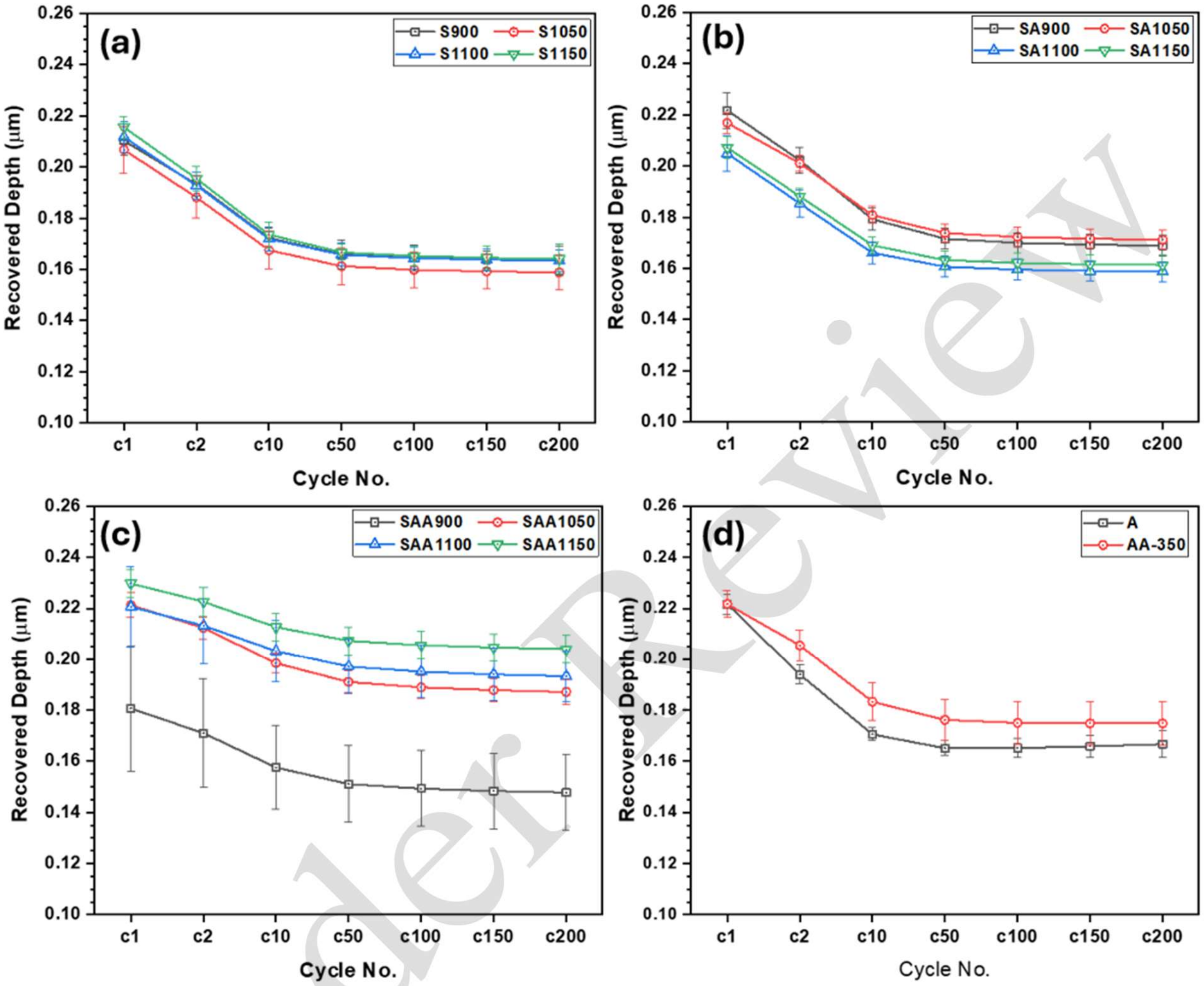

Fig. 15. Recovered depth for (a) SPS samples, (b) post annealed SPS samples, (c) aging of annealed SPS samples and commercial NiTi (subjected to similar annealing and post-annealing aging condition).

In initial cycles of CHI, high recovered depth is observed in SPS, post annealed SPS and aged samples. Recovered depth eventually decreases with increasing number of cycles. Beyond $50^{th}$ cycle, The stabilized response of ~0.16 μm recovered dept is observed in SPS samples (Fig. 15a). Similar trends are observed in our previous work [32,61].

Post annealed SPS samples show recovered depths of 0.17 μm which are marginally higher than SPS samples under the same loading conditions (Fig. 15b). SA900 and SA1050 show marginally higher recovered depth of ~0.17 μm when compared to SA1100 and SA1150 samples (0.16 μm). The improvements in recovered depths for post annealed SPS samples are marginal when compared with SPS samples. However, better results are observed after aging the post-annealed SPS samples as shown in the Fig. 15c. SAA900 dramatically shows poor performance (low recovered depth) whereas largest recovered depth of ~0.20 μm is observed in the SAA1150 among all specimens. The results are comparable to the response observed from the commercially available NiTi (when subjected to similar annealing and post-annealing aging condition) as shown in the Fig. 15d. Similar results have been achieved by wang et al.[62] in which aging the post annealed NiTi sample results in inhomogeneous distribution of $Ni_4Ti_3$ and higher recoverable strain when compared to annealed sample[63,64].

Internal stress greatly affects stress induced martensite (SIM). Presence of internal stresses results in early onset of SIM. Higher internal stress in SA900 and SA1050 triggered the onset of SIM at lower external loads. Thus, lesser external loads are required to trigger phase transformation and thus, longer recovered depth. On the other hand, the higher sintering temperatures in SA1100 and SA1150 homogenize internal stress and thus triggers SIM at higher external loads resulting in shorter recovered depth.

Aging induces the $Ni_4Ti_3$ precipitates which enhance the recovered depth. Coherent $Ni_4Ti_3$ acts as site for nucleation and easy propagation of SIM. However, coherency (size of precipitates) also depends on the grain size which further affects the SIM [65] . Smaller precipitates are known for producing coherent stress fields in the NiTi matrix which allow larger volume of SIM in and thus larger recoverable strains [65–68] .

Accumulated unrecovered depth (AUD) is another important indicator of functional fatigue and presented for all the samples in Fig. 16.

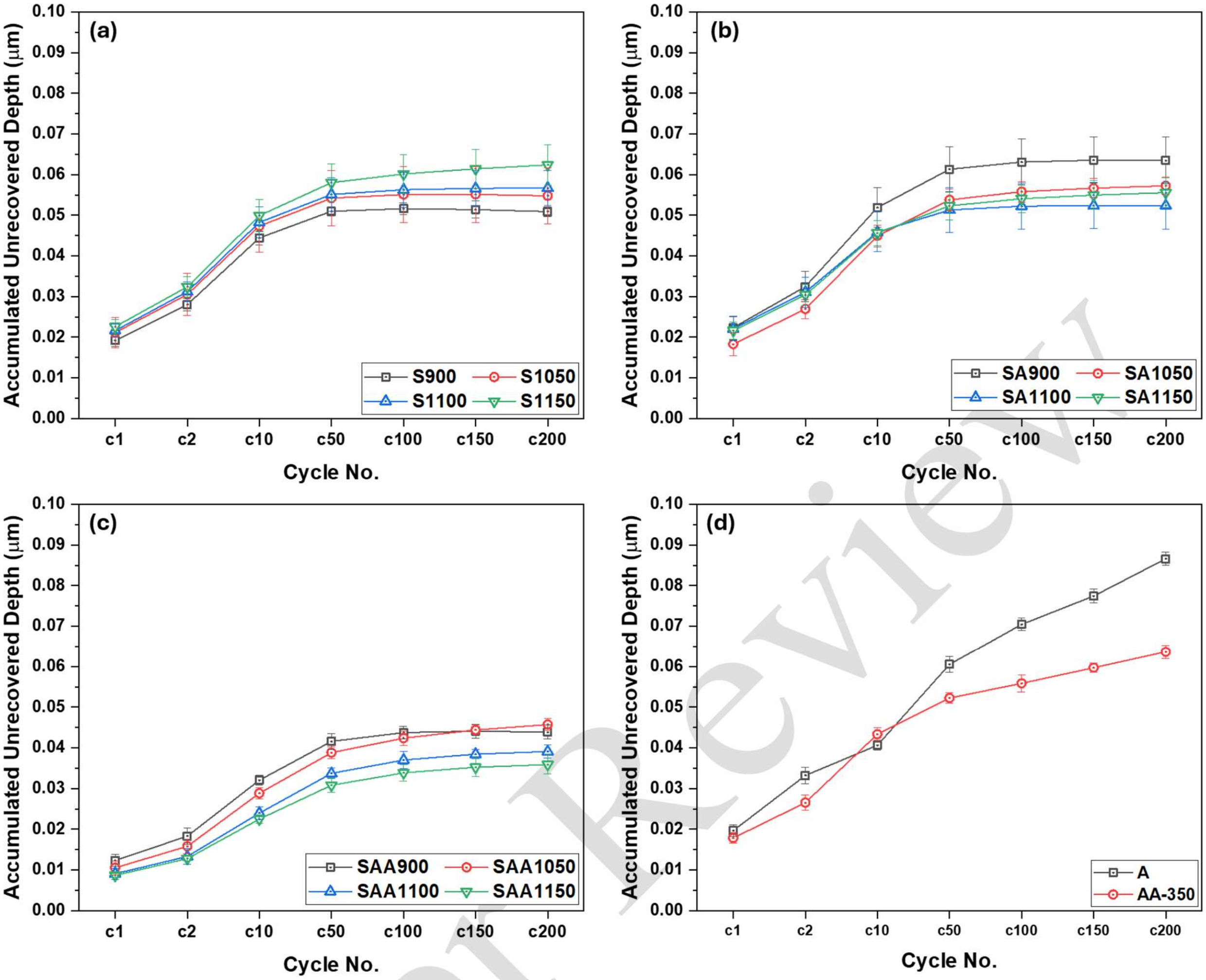

Fig. 16. Accumulated unrecovered depth for (a) SPS samples, (b) post annealed SPS samples, (c) aging of annealed SPS samples and (d) commercial NiTi (subjected to similar heat treatment).

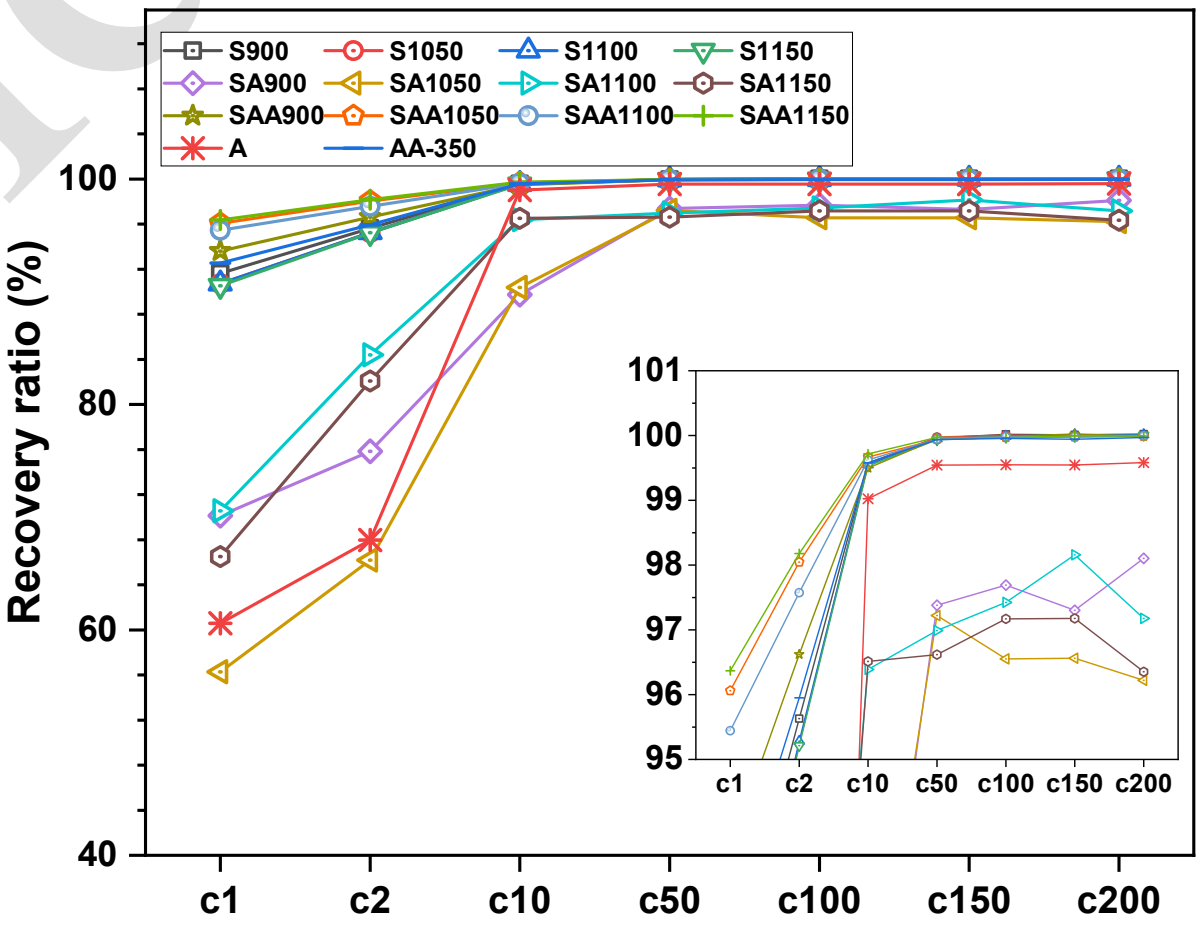

Fig. 17. Recovery ratio for SPS and commercially available NiTi specimens

SPS and post annealed SPS samples show AUD in the same range, however the aging in post annealed SPS samples resulted in least AUD even when compared to the commercial NiTi samples. AUD gradually stabilizes after 50 cycles in all the samples as shown in the Fig. 16. The resistance to plastic deformation SPS samples found to be higher than commercially available NiTi samples (Fig. 16). It is worthwhile to note that the aging in post annealed SPS samples show decreasing AUD with increasing sintering temperature profile.

It is well known that incremental plastic strains are generated by dislocation slip in stress induced martensite during the forward loading as well as during the reverse unloading in the nanoindentation test[69] . The $Ni_4Ti_3$ precipitates (smaller size) are known to resist dislocation slips thereby reducing accumulated unrecovered deformation[63,65].

### 3.6 Scratch test of SPS samples

Friction behavior at nanoscales differs considerably from those measured at macroscale. Nano scratch testing has an advantage that it helps to replicate single point sliding contact asperity which is believed to mimic the process of abrasive wear [70–72]. nano scratch test helps in evaluating near surface mechanical properties such as resistance to plastic deformation and scratching resistance. During scratch, sharp indenter is moved along the surface with progressive load. Post annealed SPS samples show larger scratch depth when compared to SPS samples. On the other hand, aging in post annealed SPS samples having the least depth during scratch (Fig. 18 and Fig.A 2).

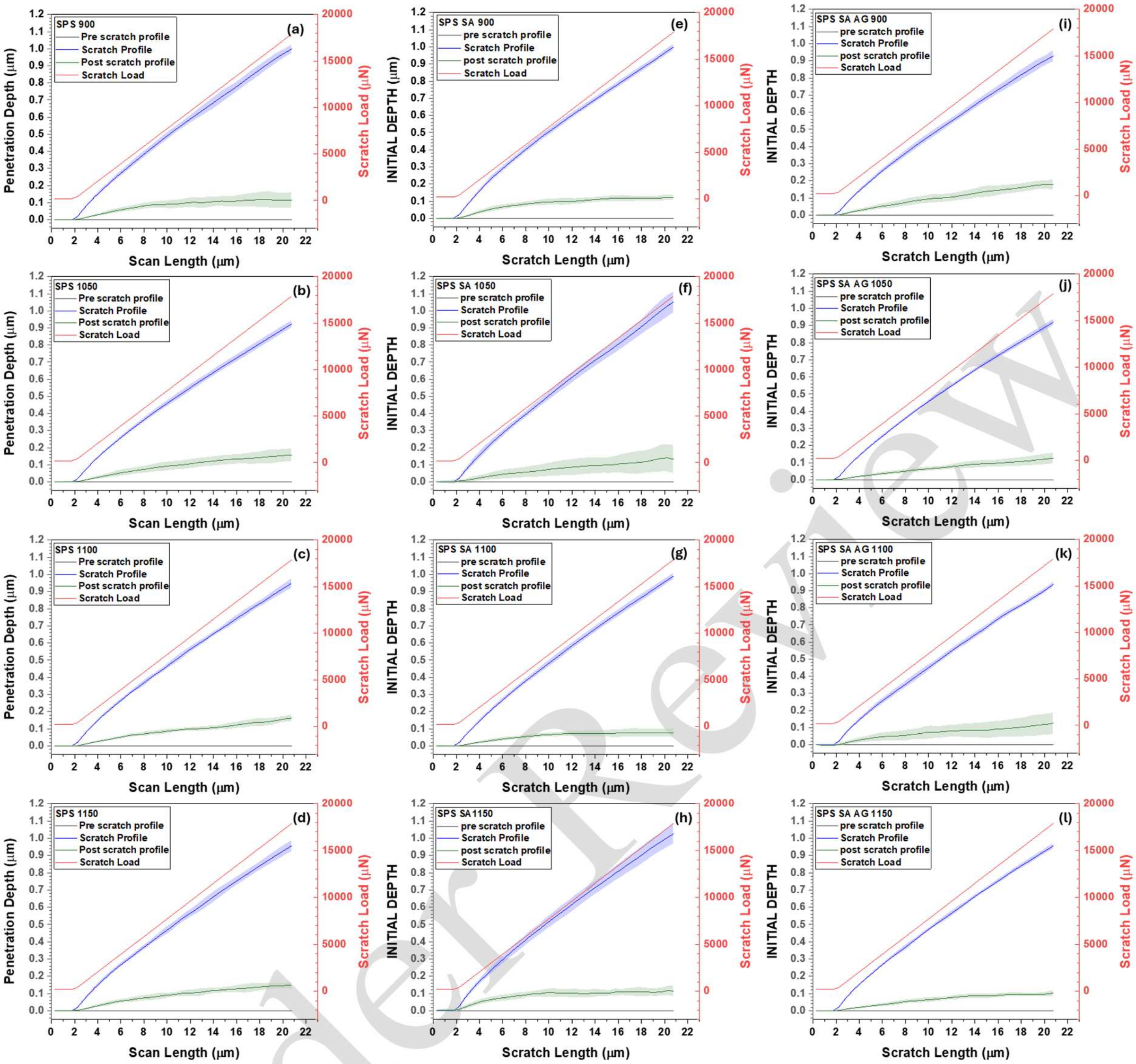

Fig. 18. Scratch test results for (a-d) SPS, (e-h) Post annealed SPS and (i-l) aging of Post annealed SPS samples.

Coefficient of friction (CoF) analysis (Fig. 19 and Fig.A 3 ) gives better understanding about the annealing effect and aging treatment on SPS samples.

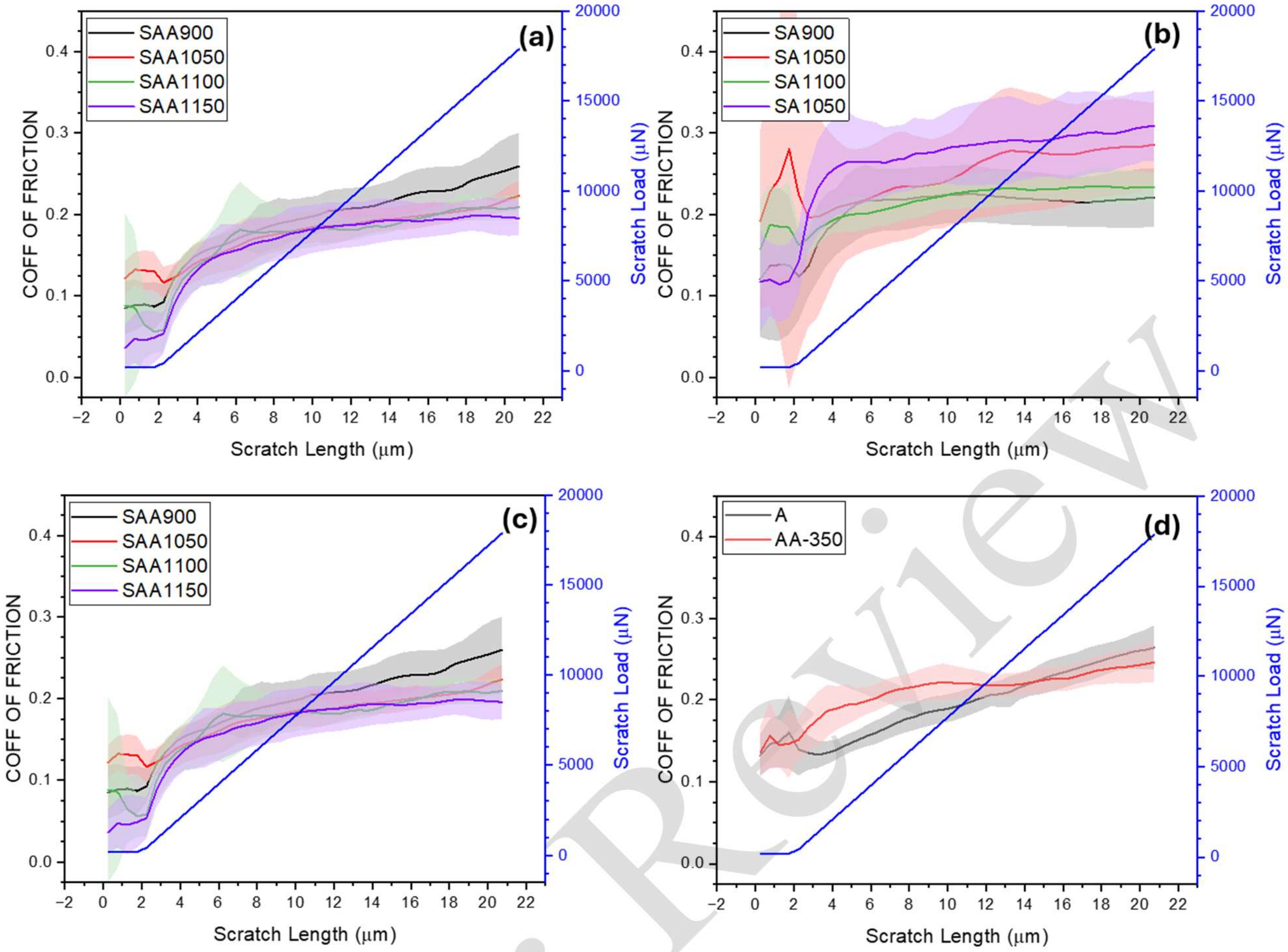

Fig. 19. Coefficient of friction (CoF) from the Scratch test results of (a) SPS, (b) Post annealed SPS and (c) aging of Post annealed SPS samples.

Effect of sintering temperature is not much distinguishable in case of SPS samples, post annealed SPS samples and aged samples. The SPS samples collectively show lower values with narrow scatter of CoF when compared to post annealed SPS samples (Fig. 19a,b). On the other hand, aging in post annealed SPS samples show lowest CoF as well as narrow scatter as shown in Fig. 19c. CoF shows stable values post 10 μm scratch length. The average CoF (for post 10 μm scratch length) shows that aging the post annealed sample results in better scratch resistance and lower CoF when compared to other SPS samples (Fig. 20). even the CoF found to be lower for SPS samples when compared to the bulk samples. as shown in the Fig. 19 and Fig. 20.

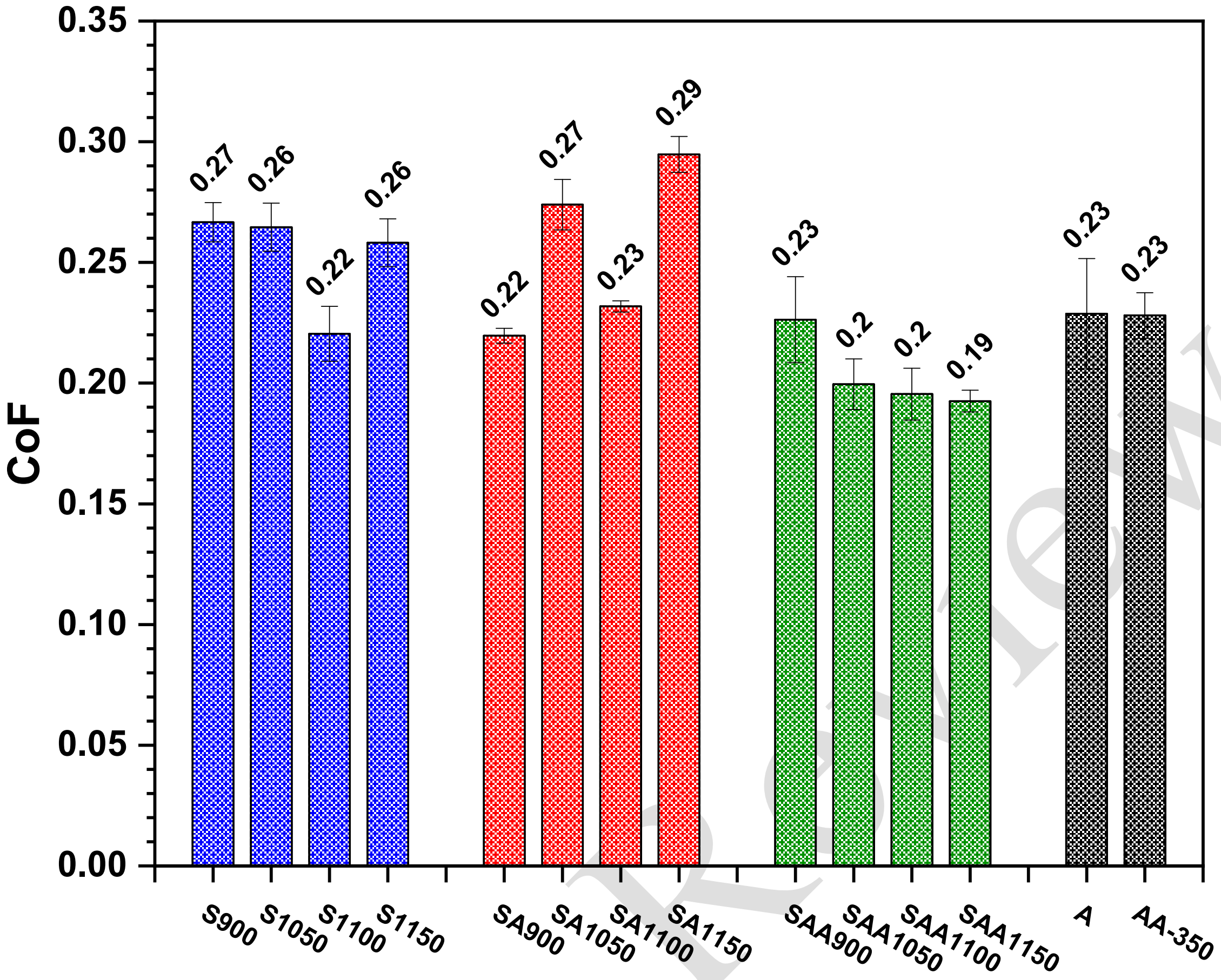

Fig. 20. Average CoF for scratch length between 10μm and 20μm SPS, Post annealed SPS, aging of Post annealed SPS and commercial samples.

SPS induced stress here can be correlated to CoF. Annealing of SPS samples results in decrease in defect density and homogenization as well as decreasing internal stress (due to SPS process). Eventually hardness of the post-annealed SPS samples decreases when compared to SPS samples, thereby increasing CoF. It is commonly observed that annealing results in decrease in hardness in NiTi[21,49] .

However, on aging the post annealed SPS samples. $Ni_4Ti_3$ precipitates were observed to enhance the scratch resistance by hindering the dislocation movement and preventing localized plastic deformation, thus reducing CoF. $Ni_4Ti_3$ precipitates are well known to improve hardness and scratch resistance [21,49] .

The lower coefficient of friction observed for the NiTi sample indicates increased resistance to sliding, resulting in lower frictional energy dissipation and diminished surface damage. This behavior suggested the improved tribological performance and potentially enhanced abrasive wear resistance of the alloy surface.

## 4. Conclusions

SPS is done with 4 different sintering temperatures at constant pressure of SPS. The influence of high temperature sintering followed by single step annealing and aging treatments on evolution of microstructure is characterized thoroughly. Additionally, functional properties were analyzed using multicycle nanoindentation and nano scratch test. Despite the porosity, the aged SPS samples demonstrated superior superelastic performance, exhibit higher recovered depths when compared to commercial alloys.

With increasing sintering temperature, the porosity decreases up to 1100 °C, however further increasing sintering temperature, the porosity increases. Whereas post annealed SPS samples exhibit better compaction, lower porosity, small ESD and high sphericity pores when compared to the SPS counterpart samples. Annealing also resulted in sharp and distinguishable transformation peaks of (austenite and R-phase transformations) whereas the CoF tends to increase for the post annealed SPS samples when compared to SPS samples.

Aging in post annealed SPS sample resulted in the $Ni_4Ti_3$ precipitates which improved the mechanical and functional properties. Large and incoherent precipitates were found in grain interior while small precipitates found near grain boundary for SAA900 specimen whereas the SAA1150 shows coherent $Ni_4Ti_3$ precipitates surrounded by large and incoherent precipitates. in The best combination of mechanical and functional properties is observed in SAA1100 and SAA1150. SAA1100 has best compaction (0.24% porosity) and best combination of functional properties (stable recovered depth of 0.2 μm, recovery ratio ~ 99.5%, accumulated unrecovered depth (AUD) ~0.03 μm for 200 cycles, avg coefficient of friction CoF ~0.18) when compared to the commercially available NiTi samples. While SAA1150 demonstrates 0.86% porosity and shows ~16.9 % higher recovered depth, ~40.5% lower AUD, ~14.5% lower CoF when compared to the commercially available NiTi sample (AA-350) when subjected to similar aging and annealing treatment).

The process, structure property relation presented in the article can be used to finetune the NiTi with porous microstructure which can be beneficial for shock absorption and energy dissipation applications.

## Acknowledgments

The financial support received for this research work from “MSCA Fellowship CZ FZU II” through registration number: CZ.02.01.01/00/22_010/0008124 is gratefully acknowledged. The work was further supported by Czech Science Foundation (CSF) from projects 25-16285S and 22-20181S and *the assistance provided by the Ferroic Multifunctionalities project, supported by the Ministry of Education, Youth, and Sports of the Czech Republic. Project No. CZ.02.01.01/00/22_008/0004591, co-funded by the European Union.* and the CzechNanoLab (LM2023051).

## Data availability

Dataset of Effect of sintering temperature and heat treatment on superelastic NiTi fabricated by spark plasma sintering method is available from Zendo. https://doi.org/10.5281/zenodo.24006004

# Appendix A

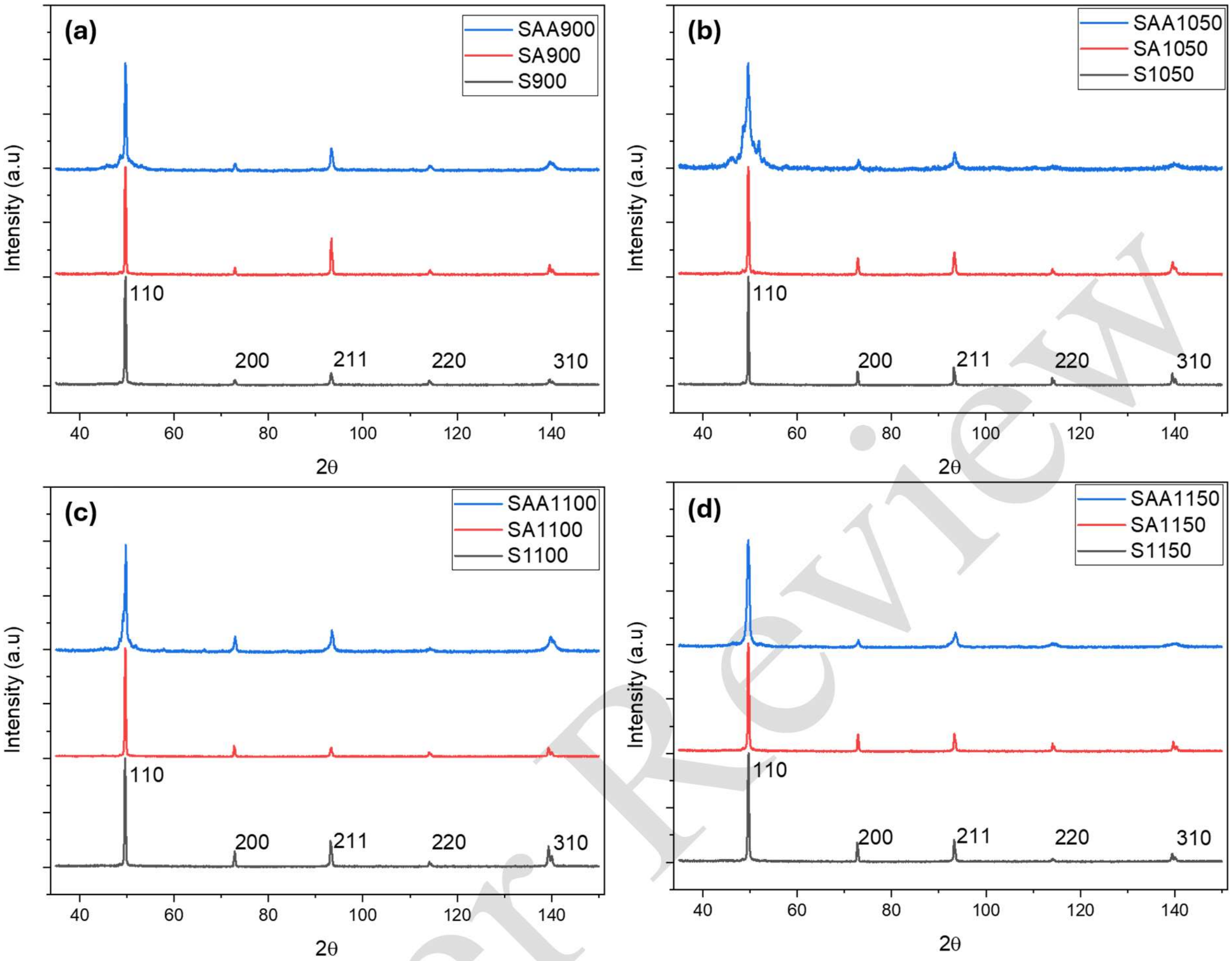

Fig. A 1. X-ray diffraction patterns for sintering temperature of (a) 900°C, (b) 1050°C (c) 1100°C and (d) 1150°C to understand the effect of annealing and aging in post annealed SPS samples.

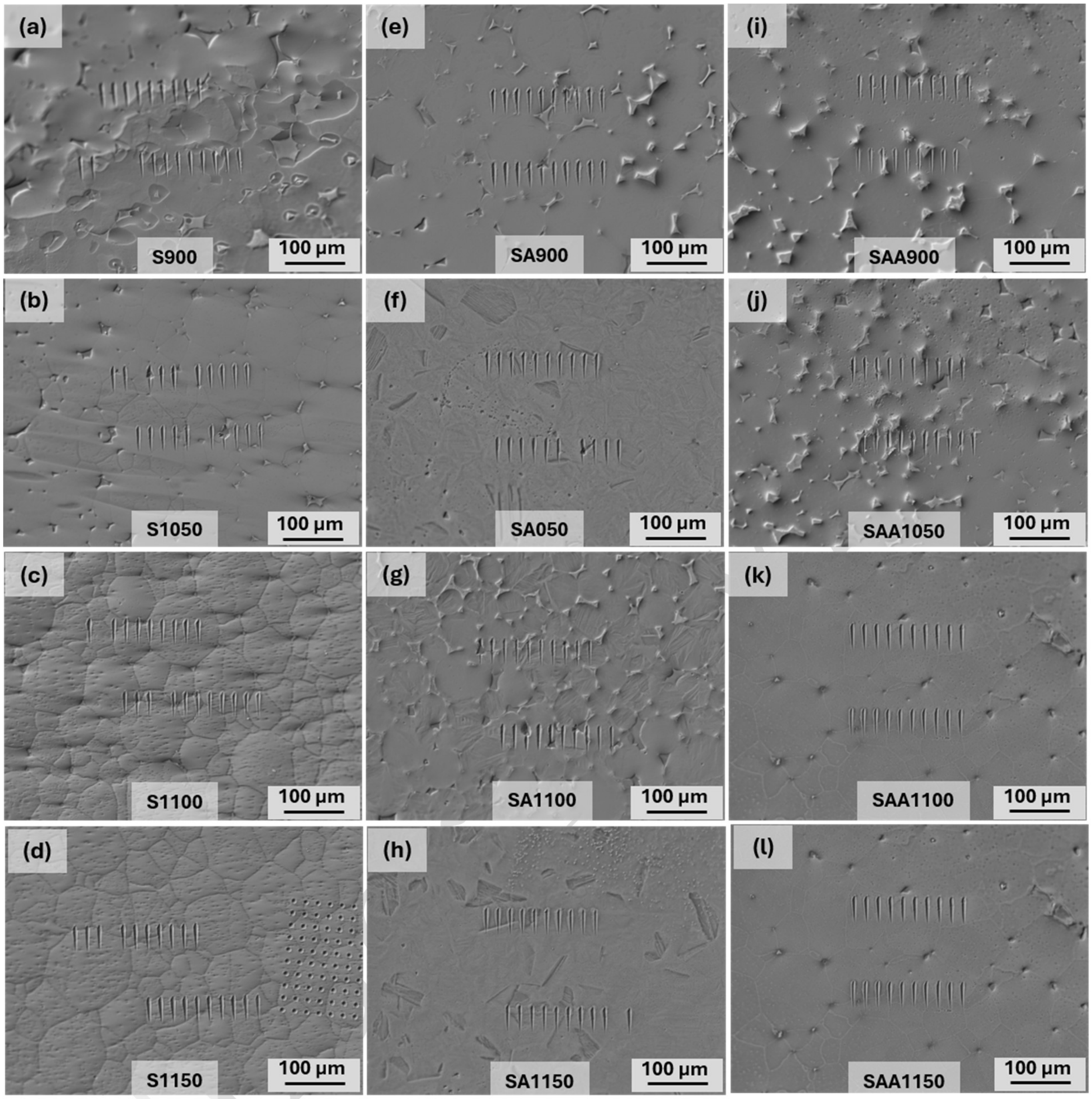

Fig.A 2. SEM images of Scratch test results for (a-d) SPS, (e-h) Post annealed SPS and (i-l) aging of Post annealed SPS samples

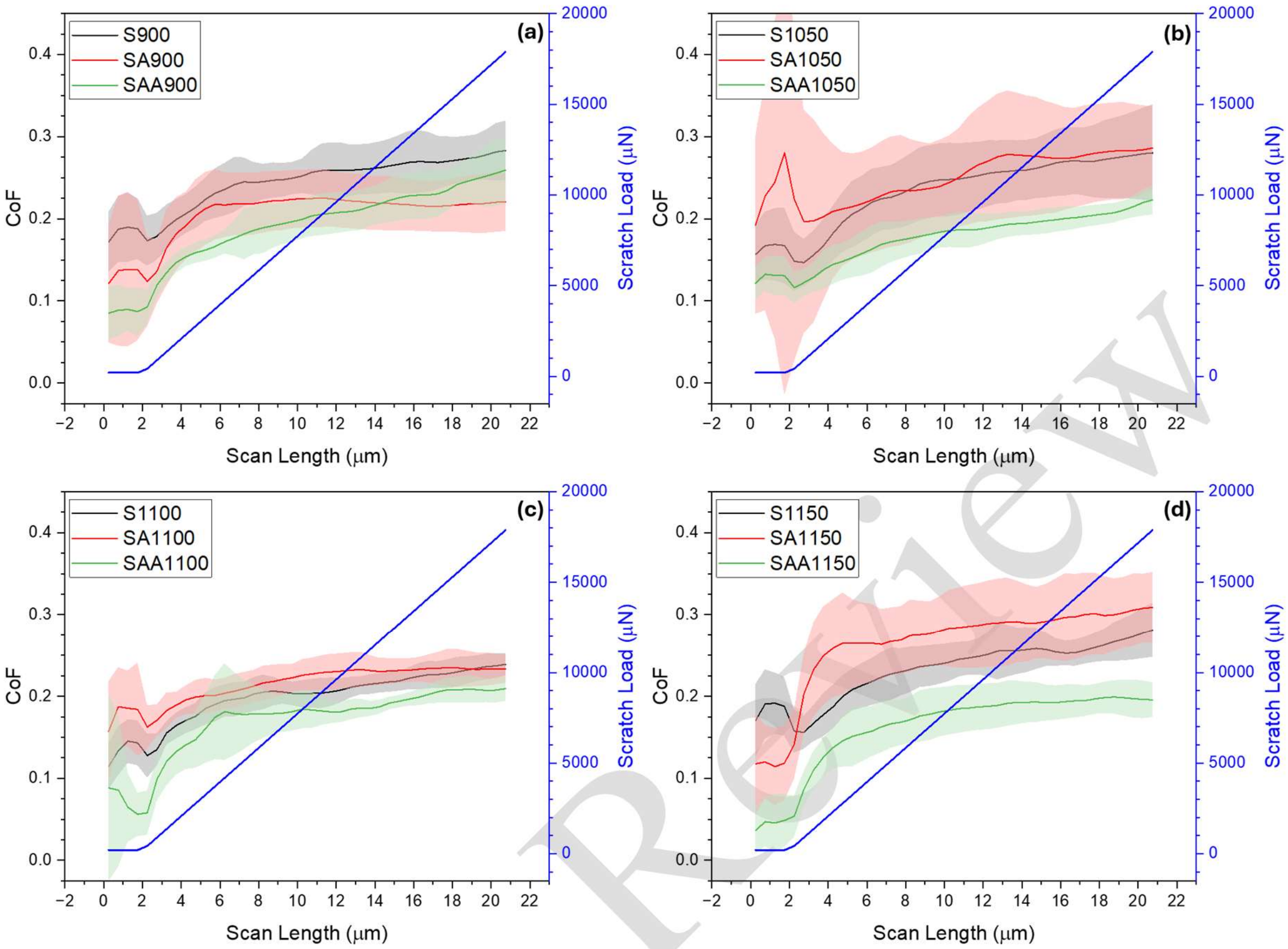

Fig.A 3 Effect of annealing and aging in post annealed SPS samples on CoF for sintering temperature of (a) 900°C, (b) 1050°C (c) 1100°C and (d) 1150°C